\documentclass[11pt, final]{article}
\usepackage{LTnotes}

\newcommand{\ads}{\mathrm{AdS}_3}
\newcommand{\TAdS}{\mathrm{TAdS}_3}
\newcommand{\Hp}{\mathbb{H}_3^+}
\newcommand{\SLR}{SL(2,\mathbb{R})}
\newcommand{\SLC}{SL(2,\mathbb{C})}
\newcommand{\SLZ}{SL(2,\mathbb{Z})}
\newcommand{\ap}{\alpha'}
\newcommand{\GN}{G_{N}}

\newcommand{\vp}{\varphi}

\title{The black hole/string transition in charged and extremal 2D black holes}
\author{Lorenzo Toni}

\affiliation{
	Center for Quantum Mathematics and Physics (QMAP)\\
	Department of Physics \& Astronomy, University of California, Davis, CA 95616 USA}

\emailAdd{ltoni@ucdavis.edu}

\abstract{In this paper, we canonically quantize the worldsheet CFT of the uncharged $\frac{SL(2,\mathbb{R})}{U(1)}$ and the charged $\frac{SL(2,\mathbb{R})\times U(1)_x}{U(1)}$ 2D black holes in Euclidean and Lorentzian signatures. In Lorentzian signature, we identify a window of discrete states, which we interpret as horizon-trapped, which closes at the black hole/string transition threshold $k=3$. Using an $O(2,2)$ solution-generating map, we construct the full $1/k$-corrected charged background, explaining the charge independence of the asymptotic winding tachyon mass. Re-examining the extremal limit, we observe that the threshold $k=3$ remains visible within the AdS$_2$ throat, where the linear-dilaton region is absent. Finally, mapping the extremal coset to the self-dual orbifold of $\text{AdS}_3$ allows us to reproduce the classical extremal entropy via Cardy's formula and recover the Schwarzian correction slightly away from extremality.}

\begin{document} 
\maketitle


\section{Introduction}\label{sec:intro}

Two-dimensional black holes that admit an exact description in terms of worldsheet CFTs occupy a special place in string theory. Their solvability makes them powerful laboratories for addressing conceptual problems in gravity that are otherwise difficult to access. 

A major advance came with Witten’s realization \cite{Witten:1991} that a two-dimensional neutral black hole can be described exactly by a gauged WZW model \cite{Gawedzki:1988, Gawedzki:1989, Gawedzki:1991} based on the coset $\frac{SL(2, \mathbb{R})}{U(1)}$. Depending on whether a compact or non-compact $U(1)$ subgroup is gauged, one obtains Euclidean or Lorentzian black hole geometries. Subsequently, the worldsheet spectrum of this black hole was studied in \cite{Dijkgraaf:1992, Hanany:2002, Yogendran:2018}, while its dual matrix model description was explored in \cite{Kazakov:2002, Fukuda:2001, Teschner:1999}, and its FZZ dual description was established in \cite{Teschner:2000, Hikida:2009, Giribet:2021, Ribault:2005}.

A different picture emerges once gauge fields are included. In \cite{McGuigan:1992} the beta-function equations of a general worldsheet CFT with a gauge field were solved, yielding a charged two-dimensional black hole. This background can be constructed via dimensional reduction of the $\frac{SL(2, \mathbb{R}) \times U(1)_x}{U(1)}$ coset model \cite{Giveon:1994, Giveon:2003}, and its thermodynamic properties were investigated in \cite{Nappi:1992, Giveon:2004, Giveon:2005}. Related stringy black hole constructions were further explored in \cite{Mandal:1991, Ishibashi:1991, Horne:1992, Gibbons:1992, Johnson:1994, Antoniadis:1994, Dei:2024}. 

On general grounds, we expect string theory at finite temperature to have an exponentially growing density of states, which makes perturbative string theory break down at the Hagedorn temperature \cite{Atick:1988}. This breakdown is intimately connected to the black hole/string transition \cite{Susskind:1993, Susskind:2021, Horowitz:1997, Horowitz:1998, Berkooz:2000, Lin:2007, Mertens:2015, Chen:2021, Chen:2022, Brustein:2021, Matsuo:2023, Ying:2025, Betzios:2024, Balthazar:2024}, which occurs when the horizon scale approaches the string length. At this threshold, the black hole transitions into a gas of highly excited fundamental strings whose entropy matches that of the black hole.

However, this standard picture does not apply when the spacetime curvature is set by a parameter of the background that is independent of the mass. A natural question is whether an analogue of the black hole/string transition exists in such backgrounds. The canonical example is string theory in $\ads$, where the curvature is fixed by the level $k$ of the underlying current algebra \cite{Berkooz:2007, Giveon_transition:2005, Lin:2007}. In that setting, a transition occurs at $k = 3$, at which the theory starts losing its normalizable vacuum. An analogous transition at $k = 3$ was identified for both the uncharged \cite{Giveon_transition:2005, Kutasov:2005} and charged \cite{Giveon:2006} two-dimensional black holes.

In this paper, we present a comprehensive investigation of both uncharged and charged 2D black holes. We perform the canonical quantization of both backgrounds in Euclidean and Lorentzian signatures, matching the resulting single-string spectra with existing results derived via BRST quantization \cite{Dijkgraaf:1992} and path-integral methods \cite{Hanany:2002, Li:2026}. We analyze the signatures of the black hole/string transition in both signatures. In particular, in Lorentzian signature we show that the window $1<j<\frac{k-1}{2}$ of discrete states, that we interpret as horizon-trapped, closes at $k=3$. Furthermore, using the solution-generating map of \cite{Chen:2022}, we construct the fully $1/k$-corrected charged geometry starting from the $1/k$-corrected uncharged background. This derivation clarifies why the asymptotic mass of the winding condensate is identical in both models and completely independent of the black hole charge: asymptotically, the charged dilaton coincides with the uncharged one up to an additive constant, so that the dilaton-induced shift of the mass of the winding condensate is the same.

Subsequently, we extend our analysis to the extremal limit of the charged 2D black hole, which is described by an asymmetric gauging of the $\frac{\SLR \times U(1)_x}{U(1)}$ coset. Upon dimensional reduction it reduces to $\text{AdS}_2$ with a gauge field and a constant dilaton \cite{Strominger:1998, Lowe:1994, Giveon:2006}. Beyond canonically quantizing the theory in both signatures, we re-examine its black hole/string transition. Previous work \cite{Giveon:2006} noted that both the Hawking temperature $T_{\text{\tiny BH}}$ and the Hagedorn temperature $T_{\text{\tiny H}}$ vanish at extremality for any $k$, suggesting that extremality itself might mark the transition point. However, this interpretation presents two distinct puzzles: the asymptotic tachyon mass exhibits no charge dependence, and the black hole and string extremal entropies match only at $k = 3$. While \cite{Giveon:2006} attributed this discrepancy to the linear-dilaton asymptotic region being pushed infinitely far away at extremality, we recently attempted to analyze the near-extremal limit of the one-loop partition function \cite{Toni:2026}. Specifically, we showed that the one-loop correction to the near-extremal entropy remains under control as long as the black hole temperature satisfies the condition $T_{\text{\tiny BH}} \gtrsim \frac{1}{4 \pi \sqrt{k}}$, where the saturation of this bound corresponds to a divergent long-string contribution to the free energy. We speculated that this threshold behavior of the partition function can be interpreted as a signature of the black hole/string transition.

In contrast, here we argue that the formal equality $T_{\text{\tiny BH}} = T_{\text{\tiny H}} = 0$ at extremality is physically uninformative, as both temperatures are simply uncharged seed values suppressed by a common redshift factor. The physical quantity is the ratio $T_{\text{\tiny H}} / T_{\text{\tiny BH}}$, which remains strictly independent of the chemical potential. We then observe that the $k=3$ threshold remains visible within the AdS$_2$ throat. While non-extremal diagnostics rely on the linear-dilaton asymptotics, in the extremal coset the string states saturating a \textquotedblleft stringy extremality bound" reside at spin $j = 1$ and remain normalizable if and only if $k > 3$. This is the vacuum-normalizability condition of $\ads$, inherited by the throat, and under spectral flow $\mathcal{D}^{+,0}_1 \simeq \mathcal{D}^{-,1}_{k/2-1}$ it maps onto the winding-condensate normalizability condition of the uncharged seed geometry. The extremal theory thus tracks the same $k = 3$ threshold as its non-extremal family and its three-dimensional $\ads$ counterpart.

While the extremal coset provides an exact worldsheet description of the $\text{AdS}_2$ throat and its $k = 3$ transition, it does not directly yield a microscopic counting of the extremal entropy. However, the authors of \cite{Giveon:2005} argued that the extremal $\frac{\SLR \times U(1)_x}{U(1)}$ coset is equivalent to the self-dual orbifold of $\ads$ \cite{Coussaert:1994, Martinec:2023}, which describes the near-horizon geometry of the extremal BTZ black hole \cite{Balasubramanian:2003, Balasubramanian:2009}. Because the near-horizon geometry of extremal BTZ and the extremal 2D black hole correspond to the exact same worldsheet CFT, their entropies are identical. Since the entropy of an extremal black hole is localized entirely within its near-horizon region, the entropy of the extremal BTZ black hole can be computed by applying Cardy's formula \cite{Cardy:1986} to the excited chiral sector of the dual CFT. This argument, which goes back to \cite{Strominger:1997}, was applied heuristically in \cite{Giveon:2006}. Here we make it precise by identifying the central charge and the excitation level of the chiral sector with the winding and momentum charges of the background.

Slightly away from extremality, the thermodynamic behavior of black holes has served as a theoretical laboratory for exploring quantum effects in semiclassical gravity. The key observation is that the quantum entropy of a black hole develops a temperature-dependent logarithmic correction near extremality. This behavior is governed by the near-horizon geometry: a near-extremal black hole features an AdS$_2$ throat with an emergent $SL(2,\mathbb{R})$ isometry. This symmetry supports large diffeomorphism and large gauge transformation modes, which turn out to be exact zero modes \cite{Sen:2012} and play a crucial role in producing the logarithmic correction of the entropy \cite{Stanford:2017, Mertens:2023}. In the semiclassical regime, the charged 2D black hole features this standard AdS$_2$ throat and its associated logarithmic entropy correction \cite{Toni:2026}; on the stringy side, an analogous result was recently derived directly from the worldsheet torus partition function \cite{Li:2026}. Deforming the self-dual orbifold slightly away from extremality allows us to reproduce this one-loop logarithmic correction for the near-extremal 2D black hole. Crucially, the vacuum module driving this behavior exists only when the $SL(2,\mathbb{C})$-invariant vacuum is normalizable, revealing that the universal Schwarzian sector breaks down precisely at the $k=3$ transition threshold.

The plan of the paper is as follows. In Section \ref{sec:sl2}, we review bosonic string theory on $\text{AdS}_3$ and on BTZ, in order to establish our conventions and notation. In Section \ref{sec:uncharged}, we present the canonical quantization of the worldsheet CFT and analyze the features of the black hole/string transition for the $\frac{\SLR}{U(1)}$ black hole in both Euclidean and Lorentzian signatures. In Section \ref{sec:charged}, we perform the corresponding analysis for the charged black hole, highlighting how its properties are inherited from the uncharged seed via the solution-generating map detailed in Appendix \ref{sec:alpha_corrections}, where the full $1/k$-corrected charged geometry is also derived. Finally, in Section \ref{sec:extremality}, we investigate the extremal and near-extremal black hole, discussing how the $k = 3$ threshold appears within the throat, reproducing the classical extremal entropy from the dual CFT and recovering the Schwarzian correction via modular invariance.

\section{Strings on $\ads$ and BTZ: a brief review}\label{sec:sl2}

To set the stage, we review the dynamics of bosonic strings on $\ads$ and the non-rotating BTZ background. Both cases will be relevant for the subsequent discussion of the 2D black hole. We keep the presentation brief, focusing on the ingredients needed in the rest of the paper; for details see \cite{Giveon:1998, Maldacena1:2001, Maldacena:2001, Ferko:2025, Kutasov:1999, Seiberg:1999} for $\ads$ and \cite{Hemming:2001, Rangamani:2008, Parsons:2009, Martinec:2023, Nippanikar:2021, Kaundinya:2024} for BTZ. Throughout the paper we set $\ap=1$. Additional conventions can be found in Appendix \ref{sec:free_boson}.

Bosonic string theory with target space $\ads$ supported by NS-NS flux is described on the worldsheet by the $\SLR$ WZW model at level $k$. The action for the WZW model is
\begin{equation}
     S = \frac{k}{2 \pi} \int d^2 \sigma \, \text{Tr} \left( g^{-1} \, \partial g \, g^{-1} \, \bar{\partial} g \right)+ \frac{i k}{12 \pi} \int_{\mathcal{B}} \text{Tr} \left( g^{-1} d g \right)^3,
\end{equation}
where $g \in \SLR$ and $\mathcal{B}$ is a three-dimensional manifold with $\partial \mathcal{B}$ equal to the worldsheet. Since $H^3(\SLR)=0$, the above action is independent of the choice of $\mathcal{B}$ for any real value of the level $k$. As a consequence, $k$ is not quantized. Strictly speaking, one considers the universal cover $\widetilde{SL}(2, \mathbb R)$ in order to have a non-compact time direction; we will leave this implicit in what follows. The WZW model has a set of left- and right-moving conserved currents
\begin{equation}
    J^a = k \, \text{Tr}\left( T^a \partial g \, g^{-1} \right), \qquad \bar{J}^a = k \,  \text{Tr} \left( (T^a)^* \, g^{-1}  \, \bar{\partial} g \right) ,
\end{equation} 
where $T^a$ ($a=1,2,3$) form a basis of the zero mode $\mathfrak{sl}(2,\mathbb{R})$ algebra. In particular, they satisfy the commutation relation $\left[ T^a, T^b \right]=  \,f^{ab}_c \, T^c$, and they are normalized as $\text{Tr}(T^a T^b) = \frac{1}{2} \eta^{ab}$, with Killing metric $\eta^{ab}=\text{diag}(1,1,-1)$. An explicit representation satisfying these conditions is given in terms of the Pauli matrices:
\begin{equation}
    T^1 = \frac{1}{2} \sigma_3, \qquad T^2 = \frac{1}{2} \sigma_1, \qquad T^3 = -\frac{i}{2}\sigma_2.
\end{equation}

To study the dynamics of strings on $\ads$, we adopt the KAK parametrization
\begin{equation}\label{eq:sl2_ads3}
    g = e^{-(t + \theta)T^3} \, e^{2\rho T^2} \, e^{-(t-\theta) T^3},
\end{equation}
where $t \in \mathbb R$, $\rho \geq 0$ and $\theta \in [0,2 \pi)$. At the algebra level, it is convenient to work in the elliptic basis, with ladder operators $T^\pm= T^1 \pm i T^2$ obeying
\begin{equation}
    \left[ T^\pm, T^3 \right] = \pm i T^\pm, \qquad \left[ T^+, T^- \right] = 2iT^3.
\end{equation}
This is the natural basis to express the spectrum in terms of the conserved charge associated with $J^3$, which corresponds to the timelike direction of the Killing metric. In this parametrization, the currents associated with the timelike generator read
\begin{equation}\label{eq:sl2_charges}
    J^3 = k \left( \cosh^2(\rho)  \partial t - \sinh^2(\rho) \partial \theta \right), \qquad \bar J^3 =  k \left( \cosh^2(\rho) \bar \partial t + \sinh^2(\rho) \bar \partial \theta \right),
\end{equation}
and the corresponding conserved charges are 
\begin{equation}
    \begin{split}
        J_0^3  = \oint \frac{d\sigma}{2 \pi} J^3, \qquad \bar J_0^3 =  \oint \frac{d \sigma}{2 \pi} \bar{J}^3.
    \end{split}
\end{equation}
The energy $E$ and angular momentum $\ell$ are related to these zero modes as $E=J_0^3 + \bar{J}_0^3$ and $\ell = J_0^3 -\bar{J}_0^3$.
 
The Sugawara construction gives a worldsheet Virasoro algebra with central charge $c_{\mathfrak{sl}(2)} = \frac{3k}{k-2}$. Representations of the $\mathfrak{sl}_k(2, \mathbb R)$ current algebra are labeled by the quantum numbers $j$ and $m$, where $j$ fixes the quadratic Casimir and $m$ is the eigenvalue under $J_0^3 \ket{j,m} = m \ket{j,m}$. The spectrum of strings on $\ads$ can then be split into two sectors \cite{Maldacena1:2001}. The unflowed sector consists of the discrete series $\mathcal{D}^\pm_j \times \mathcal{D}^\pm_j$ and the continuous series $\mathcal{C}^\alpha_j \times \mathcal{C}_j^\alpha$ of the zero-mode algebra. The discrete series consists of lowest- and highest-weight representations
\begin{equation}
\begin{split}
    \mathcal{D}^+_j = \lbrace \ket{j,m}, \, m = j + q \rbrace, \qquad \mathcal{D}^-_j =\lbrace \ket{j,m}, \, m = -j - q \rbrace, \qquad q \in \mathbb Z_{\geq 0},
    \end{split}
\end{equation}
with $j$ satisfying the bound $\frac{1}{2} < j < \frac{k-1}{2} \, (j \in \mathbb R)$, whereas the continuous representations are 
\begin{equation}
    \mathcal{C}_j^\alpha = \lbrace \ket{j,m, \alpha}, \, m = \alpha + n \rbrace, \qquad j = \frac{1}{2} + i s, \quad s \in \mathbb R, \quad \alpha \in [0, 1), \quad n \in \mathbb Z.
\end{equation}
These zero-mode states are primary states (annihilated by $J^a_{n>0}$), from which full affine representations are built by acting with the creation operators $J_{-n}^a$ ($n>0$). In particular, states at the affine level $N$ are obtained by acting with $\prod_i J_{-n_i}^{a_i}$ with $\sum_i n_i = N$. 

On the other hand, the flowed sector comprises the representations $\mathcal{D}^{\pm,w}_j \times \mathcal{D}^{\pm,w}_j$ and $\mathcal{C}^{\alpha,w}_j \times \mathcal{C}_j^{\alpha,w}$ ($w \in \mathbb{Z}$). These are generated by applying $w$ units of spectral flow, under which the conserved charges transform as $J_0^3 \to  J_0^3 - \frac{k}{2}w$ and $\bar J_0^3 \to  \bar J_0^3 - \frac{k}{2}w$. This operation yields new, inequivalent representations of the current algebra that are required for modular invariance. Physically, $w$ is the number of times the string winds around the angular direction near the boundary. Since the corresponding circle is contractible, $w$ is not a conserved quantum number: the string can unwind by passing through the origin. 

Overall, the conformal dimensions of an arbitrary single-string state are
\begin{equation}\label{eq:ads_h}
    h = - \frac{j(j-1)}{k-2} - \frac{k}{4}w^2 -mw + N, \qquad \bar h = - \frac{j(j-1)}{k-2} - \frac{k}{4}w^2 -\bar m w + \bar N,
\end{equation}
with total charge eigenvalues $J_0^3 \ket{j,m} = \left( m + \frac{kw}{2} \right) \ket{j,m}$ and $\bar J_0^3 \ket{j,\bar m} = \left( \bar m + \frac{kw}{2} \right) \ket{j,\bar m}$. Because of the isomorphism $\mathcal{D}^{+,w}_j \simeq \mathcal{D}^{-,w+1}_{\frac{k}{2} - j}$, we consider only the lowest-weight representations $\mathcal{D}^{+,w}_j$ to avoid double-counting states. 

Finally, in order to obtain a consistent string background, we introduce an internal, compact, and unitary CFT with central charge $c_{\rm int} = 26 -c_{\mathfrak{sl}(2)}$, so that the central charge of the matter sector cancels the ghost contribution. The physical Hilbert space is then obtained by imposing the Virasoro constraints
\begin{equation} \label{eq:vir_constraints}
\left(L_n +L_n^{\rm int} -\delta_{n,0} \right) \ket{\rm physical} = 0, \qquad \left( \bar L_n + \bar L_n^{\rm int} -\delta_{n,0} \right) \ket{\rm physical} = 0, \quad n \geq 0,
\end{equation}
which imply the level-matching condition $\left( L_0 + L_0^{\rm int} \right)\ket{\rm physical} = \left( \bar L_0 + \bar L_0^{\rm int} \right)\ket{\rm physical}$.

With the above discussion of the representation theory of $\mathfrak{sl}_k(2, \mathbb R)$ at hand, we can now analyze the case of the non-rotating BTZ black hole, which is obtained as a discrete quotient of $\ads$ by a hyperbolic element of $\SLR$ \cite{Horowitz:1993, Li:2024}. The worldsheet theory is therefore the same WZW model, now subject to an orbifold projection. To make the orbifold manifest, we employ the hyperbolic parametrization 
\begin{equation}\label{eq:sl2_btz}
    g= e^{(\theta+t)T^1} \, e^{2\rho T^2} \, e^{(\theta-t)T^1},
\end{equation}
with $t, \, \theta \in \mathbb R$ and $\rho > 0$. The BTZ geometry corresponds to the identification $\theta \sim \theta + 2\pi r_0$ acting on the group elements as $g \to e^{2\pi r_0 T^1} g e^{2 \pi r_0 T^1}$, with $r_0$ being a dimensionless constant.

The parametrization \eqref{eq:sl2_btz} is naturally associated with the hyperbolic basis of the current algebra, in which we diagonalize the spectrum with respect to the spacelike current $J^1$ generating spatial translations along $\theta$. Defining the ladder operators as $T^\pm = T^2 \mp T^3$, the commutation relations are
\begin{equation}
    \left[ T^1, T^\pm \right] = \pm T^\pm, \qquad \left[ T^+, T^- \right] = 2 T^1.
\end{equation}
The conserved currents explicitly read
\begin{equation}\label{eq:btz_charges}
    J^1 = k\left(\cosh^2(\rho) \partial \theta - \sinh^2(\rho) \partial t \right), \qquad  \bar{J}^1 = k\left(\cosh^2(\rho) \bar \partial  \theta + \sinh^2(\rho) \bar \partial t \right),
\end{equation}
with zero modes $J_0^1$ and $\bar J_0^1$. The target-space energy and angular momentum are defined as $E= J_0^1 - \bar J_0^1$ and $\ell = J_0^1+\bar J_0^1$. 

The same representations as in the elliptic case are now decomposed into continuous eigenvalues $\lambda, \bar\lambda \in \mathbb{R}$ of $J_0^1, \bar J_0^1$. Unbroken angular translations require physical states in the untwisted sector to obey the angular momentum quantization condition $r_0 \ell = r_0(\lambda + \bar\lambda) \in \mathbb{Z}$.

On the other hand, twisted sectors correspond to strings winding $n$ times around the non-contractible angular circle. These states are generated by spectral flow with parameters $w = n r_0$ and $\bar w = -n r_0$ \cite{Hemming:2001}, under which the conserved charges shift as $J_0^1 \to J_0^1 + \frac{k n r_0}{2}$ and $\bar J_0^1 \to \bar J_0^1 - \frac{k n r_0}{2}$. Because the orbifold breaks the full $\text{SL}(2, \mathbb{R})$ symmetry down to a hyperbolic $U(1)$ subgroup, spectral flow is no longer an automorphism of the full symmetry algebra.

Crucially, these equal and opposite shifts of the conserved charges affect the definition of the target-space energy. While a naive identification yields $E=\lambda-\bar \lambda + k n r_0$, the additional contribution $k n r_0$ represents a purely spatial winding energy. Following \cite{Rangamani:2008}, we identify the physical generator of time translations as $J_0^1 - \bar{J}_0^1 - k n r_0$, which reduces the target-space energy to $E=\lambda-\bar{ \lambda}$.

Overall, the spectrum of conformal weights is 
\begin{equation}\label{eq:btz_h}
    h=-\frac{j(j-1)}{k-2}+\lambda r_0 n+\frac{k}{4}n^2r_0^2 + N,\qquad
    \bar h=-\frac{j(j-1)}{k-2}-\bar\lambda r_0 n+\frac{k}{4}n^2r_0^2 + \bar N.
\end{equation}
Finally, the physical Hilbert space is constructed by coupling the theory to an internal CFT and imposing the Virasoro constraints \eqref{eq:vir_constraints}.

\section{Uncharged black hole}\label{sec:uncharged}

Usually, the black hole/string transition occurs when the size of the black hole approaches the string scale \cite{Susskind:1993, Horowitz:1997, Horowitz:1998, Susskind:2021}. Since the curvature at the horizon is set by the mass, this happens when the mass approaches a specific value. This picture does not apply when the curvature is set by a parameter of the background that is independent of the mass. A prime example where this traditional picture of the black hole/string transition does not directly apply is provided by asymptotically linear dilaton backgrounds \cite{Giveon_transition:2005, Kutasov:2005, Giveon:2006, Giveon:2007}. In this work, we focus on the $\frac{\SLR}{U(1)}$ neutral black hole and its charged counterpart \cite{McGuigan:1992, Giveon:2003}. In the following, we consider the former, leaving the discussion of the latter to Section \ref{sec:charged}.

\subsection{Euclidean cigar}\label{sec:uncharged_euclidean}

From the semiclassical point of view, the neutral 2D black hole geometry is a solution of the low-energy string effective action in two spacetime dimensions ($8 \pi G_N=1$) \cite{Gibbons:1992}
\begin{equation}\label{eq:uncharged_target_action}
    I_{(2)} = \frac{1}{2}\int d^2 x \, \sqrt{-g} \, e^{-2 \Phi} \left( \mathcal R  + 4 \left( \nabla \Phi \right)^2   + \frac{4}{k} \right),
\end{equation}
where $\mathcal R$ is the Ricci scalar, $\Phi$ is the dilaton, and the last term represents a cosmological constant contribution. Here, $k$ is the level of the underlying current algebra. The relevant solution of the equations of motion of the above action is 
\begin{equation} \label{eq:uncharged_2Dbh}
    \begin{aligned}
        ds_{(2)}^2 = k \left(-\tanh^2(\rho) dt^2 + d \rho^2\right), \qquad \Phi=\Phi_0-\frac{1}{2}\ln \left( \cosh^2(\rho) \right),
    \end{aligned}
\end{equation}
where $t \in \mathbb R$, $\rho \geq 0$ and $\Phi_0$ is the value of the dilaton at the horizon. Upon the change of coordinates 
\begin{equation} \label{eq:uncharged_change_coord}
    v \, = \, 2 \, t, \qquad r \, = \, \frac{2 \, e^{-2 \Phi}}{\sqrt{k}},
\end{equation}
the above geometry \eqref{eq:uncharged_2Dbh} can be interpreted as a two-dimensional version of the Schwarzschild black hole: 
\begin{equation}\label{eq:uncharged_2d_rn}
    \begin{split}
        d s^2_{(2)} &=  \frac{k}{4} \left( - f(r) \, dv^2 + \frac{d r^2}{r^2 \, f(r)} \right), \qquad f(r) \, = \, 1 - \frac{2 \, M_{\text{\tiny BH}}}{r}, \\
         \Phi & = - \frac{1}{2} \, \ln \left( \frac{\sqrt{k} \, r}{2} \right).
    \end{split}
\end{equation}
The singularity is located at $r=0$ and the horizon at 
\begin{equation}\label{eq:uncharged_bh_mass}
    r_+ = 2M_{\text{\tiny BH}}= \frac{2 e^{-2 \Phi_0}}{\sqrt{k}}.
\end{equation}
Applying the standard semiclassical analysis, one finds that the Hawking temperature and the entropy of the black hole are \cite{Nappi:1992, Giveon:2004}
\begin{equation} \label{eq:uncharged_classical_temp}
    T_{\text{\tiny BH}}= \frac{1}{2 \pi \sqrt{k}}, \qquad S_{\text{\tiny BH}} = 2 \,\pi \, \sqrt{k} \,  M_{\text{\tiny BH}} = 2 \pi e^{-2 \Phi_0}.
\end{equation}

A stringy realization of this black hole is provided by the $\frac{\SLR}{U(1)}$ gauged WZW model \cite{Witten:1991}. The $\frac{\SLR}{U(1)}$ black hole in Euclidean signature is obtained by choosing the $U(1)$ gauge group to be compact. Loosely speaking, this corresponds to gauging the $J^3+\bar{J}^3$ timelike current combination \eqref{eq:sl2_charges} of the original $\mathfrak{sl}_k(2, \mathbb R)$ algebra. It is then convenient to work in the elliptic basis of $\mathfrak{sl}_k(2,\mathbb R)$, which we used in Section \ref{sec:sl2} to describe strings propagating on $\ads$. In target space, this gauging procedure removes the time direction, leaving the angular direction of $\ads$ to play the role of the thermal circle.

More explicitly, we start from the KAK parametrization \eqref{eq:sl2_ads3} of $\SLR$, and we gauge the compact $U(1)$ subgroup acting as $g \to e^{2 \eta T^3} \,  g \, e^{2  \eta  T^3}$, with $\eta$ being the gauge parameter. The gauged action then reads
\begin{equation}
    \begin{split}
        & S = \frac{k}{\pi} \int d^2 \sigma \, \Bigg(  - \cosh^2(\rho) \, \partial t \, \bar{\partial} t  + \partial \rho \, \bar{\partial} \rho + \sinh^2(\rho) \, \partial \theta \, \bar{\partial} \theta + \sinh^2(\rho) ( \partial \theta \bar{\partial} t - \partial t \bar{\partial} \theta ) \\
        & - 4 \cosh^2(\rho) \, \mathcal A \, \bar{\mathcal A} + 2 \left( \cosh^2(\rho) \, \bar{\partial} t + \sinh^2(\rho) \, \bar{\partial} \theta \right) \mathcal A + 2 \left( \cosh^2(\rho) \, \partial t - \sinh^2(\rho) \, \partial \theta \right) \bar{\mathcal A} \Bigg),
    \end{split}
\end{equation}
where $\mathcal A$ and $\bar{\mathcal A}$ are the components of the worldsheet gauge field. The above action is invariant under the gauge transformations
\begin{equation}
    t \to t - 2 \, \eta, \qquad \mathcal A \to \mathcal A - \partial \eta, \qquad \bar{\mathcal A} \to \bar{\mathcal A} - \bar{\partial} \eta.
\end{equation}
Integrating out the gauge field and imposing the gauge-fixing condition $t=0$ yields the analytic continuation of the target-space geometry \eqref{eq:uncharged_2Dbh}.

From an algebraic point of view, the gauging procedure lowers the central charge by one, so that the overall central charge of the $\frac{\SLR}{U(1)}$ coset model is $c_{\text{coset}} = \frac{3k}{k-2} - 1$. As usual, internal consistency requires us to couple this coset model to an internal CFT with central charge $c_{\text{int}} = 26 - c_{\text{coset}}$. Since the full Virasoro generator on the worldsheet is 
\begin{equation}
     L_0 = L_0^{SL(2)} - L_0^{U(1)_{\text{gauge}}} + L_0^{\text{int}},
\end{equation}
the worldsheet conformal dimensions read
\begin{equation}
\begin{split}
    h = -\frac{j (j-1)}{k-2} -m w -\frac{k w^2}{4} +N +h_{\text{int}} - \frac{u^2_{\text{gauge}}}{4}, \\ 
    \bar h = -\frac{j (j-1)}{k-2} - \bar m w -\frac{k w^2}{4} + \bar{N} +\bar h_{\text{int}} - \frac{\bar u^2_{\text{gauge}}}{4},
    \end{split}
\end{equation}
where $u_{\text{gauge}}$ and $\bar u_{\text{gauge}}$ are the charges under the $U(1)$ gauge group. In an arbitrary spectral flow sector, from the $J^3 J^3$ OPE we find 
\begin{equation}
    \begin{split}
        \frac{u_{\text{gauge}}}{2}  = \frac{m + \frac{kw}{2}}{i \, \sqrt{k}}, \qquad \frac{\bar{u}_{\text{gauge}}}{2} = \frac{\bar{m}+ \frac{kw}{2}}{i \, \sqrt{k}},
    \end{split}
\end{equation}
which imply the identification $L_0^{U(1)_{\text{gauge}}} = - \frac{(J^3_0)^2}{k}$. Furthermore, the gauge condition 
\begin{equation}
    \left( J_{0}^3 + \bar{J}_{0}^3 \right) \ket{\rm state} =0 \Longrightarrow m+\bar{m} +kw  =0,
\end{equation}
along with the angular momentum $\ell = m - \bar{m} \in \mathbb Z$ around the thermal circle, fixes the values of $m$ and $\bar m$:
\begin{equation}
    m = \frac{\ell - kw}{2}, \qquad \bar m = -\frac{\ell + kw}{2}.
\end{equation}
Consequently, the conformal dimensions take the form
\begin{equation}\label{eq:uncharged_ws_spectrum}
    \begin{split}
    h & =- \frac{j(j-1)}{k-2} + \frac{(\ell - kw)^2}{4k} + N + h_{\text{int}} , \\
    \bar h & = -\frac{j (j-1)}{k-2} + \frac{(\ell + kw)^2}{4k} + \bar N + \bar h_{\text{int}},
    \end{split}
\end{equation}
where now $w$ denotes the winding number of the string around the compact time direction of the cigar. The corresponding level matching condition is given by $\ell w=(N+ h_{\rm int})-(\bar N+\bar h_{\rm int})$. These expressions agree with the spectrum obtained in \cite{Dijkgraaf:1992, Hanany:2002}.

Given the worldsheet spectrum of the theory, the Hagedorn behavior of the system is encoded in the mode wound around the thermal circle. Focusing on the $N=0$ affine level and the identity sector of the internal CFT $h_{\rm int}=0$, the winding states with $\ell = 0$, $w=\pm 1$ leave the discrete part of the spectrum at $k=3$ \cite{Giveon_transition:2005, Kutasov:2005, Giveon:2006}. Indeed, imposing the on-shell condition $h= \bar h=1$ in \eqref{eq:uncharged_ws_spectrum} yields
\begin{equation}\label{eq:uncharged_norm_states}
    j(j-1) = \frac{(k-2)(k-4)}{4} \longrightarrow j = \frac{k-2}{2},
\end{equation}
which satisfies the constraint $\frac{1}{2}<j<\frac{k-1}{2}$ only if $k>3$; the other root lies outside the unitarity window. The winding states that disappear from the discrete part of the spectrum reach the bottom of the continuous part of the spectrum exactly at $k=3$. This can be seen by plugging $j = \frac{1}{2} +is$ into \eqref{eq:uncharged_ws_spectrum} and imposing the on-shell condition:
\begin{equation}
    \frac{s^2}{k-2} + \frac{1}{4(k-2)} + \frac{k}{4} = 1 \Longrightarrow s^2 = - \frac{(k-3)^2}{4}.
\end{equation}
These winding states can be on-shell only when $s=0$, i.e. for $k=3$, in which case they sit exactly at the threshold of the continuum and are marginal. Finally, these states become non-normalizable for $k<3$, signaling the breakdown of the black hole interpretation associated with the $\frac{\SLR}{U(1)}$ coset.

While this simple worldsheet analysis demonstrates that the transition point is determined solely by the level $k$, it cannot characterize the thermodynamic nature of this phase transition. To analyze the thermodynamics, we must examine the system from the perspective of the asymptotic CFT in the linear dilaton background. Asymptotically, the target-space geometry \eqref{eq:uncharged_2Dbh} in Euclidean signature reduces to 
\begin{equation}\label{eq:uncharged_asymptotic}
    \begin{split}
        ds^2 \sim  \, R^2(\infty) d \theta^2 + d \rho^2, \qquad \Phi \sim  - V \rho,
    \end{split}
\end{equation}
where $R(\infty)=\sqrt{k}$ is the asymptotic radius of the thermal circle. Here we have rescaled $\rho \to \rho/\sqrt{k}$, so that $\rho$ measures the proper radial distance. Because the dilaton couples to the worldsheet curvature, it enters the worldsheet action at one higher order in $1/k$ relative to the metric. Consequently, the asymptotic slope of the dilaton receives $1/k$ corrections \cite{Dijkgraaf:1992, Tseytlin:1994, Bars:1993}, which are crucial for determining the mass of the winding mode. These corrections are parametrized in \eqref{eq:uncharged_asymptotic} by $V$. Since the linear dilaton direction contributes $c_{\Phi} = 1+6V^2$ \cite{Polchinski:2007}, the total central charge of the asymptotic CFT is  $c_{\text{bdy}} = 2 + 6 V^2$. As usual, this asymptotic CFT has to be coupled to an internal CFT such that $c_{\text{bdy}} +c_{\text{int}}=26$. Matching $c_{\rm bdy}$ with the central charge of the exact coset $c_{\rm coset}$ determines $V$:
\begin{equation}\label{eq:uncharged_dilaton_gap}
    V^2 =\frac{1}{k-2}.
\end{equation}
Alternatively, $V$ can be extracted directly from the $1/k$-corrected geometry, as detailed in Appendix \ref{sec:alpha_corrections}.

An arbitrary state in the spectrum of this asymptotic CFT carries momentum $\ell$ and winding $w$ around $\mathbb{S}^1_\infty$, and momentum $p$ along the radial direction. The corresponding primary operators take the form
\begin{equation}
\mathcal{V}_{p,\ell, w} \sim e^{(-V + ip) \rho}\,e^{ip_{\text{\tiny L}} \theta_{\text{\tiny L}}+ip_{\text{\tiny R}} \theta_{\text{\tiny R}}},
\end{equation}
with conformal dimensions 
\begin{equation}
h_{p,\ell,w} = h_{\Phi} + \frac{p_{\text{\tiny L}}^2}{4} + N + h_{\rm int}, \qquad \bar{h}_{p,\ell,w} = \bar{h}_{\Phi} + \frac{ p_{\text{\tiny R}}^2}{4} + \bar N + \bar h_{\rm int}.
\end{equation}
The dilaton contribution $h_{\Phi}$ and the momenta $p_{\text{\tiny L}}, \, p_{\text{\tiny R}}$ are given by
\begin{equation}\label{eq:dilaton_charge}
h_{\Phi} = \bar h_{\Phi} = \frac{1}{4} \left( p^2 + V^2 \right), \qquad p_{\text{\tiny L,R}}= \frac{\ell}{R(\infty)} \pm w R(\infty).
\end{equation}
The winding mode is associated with the vertex operator $\mathcal{V}_{p,0,1}$, corresponding to $w=1$, $\ell=0$, and $N = h_{\rm int}=0$. By expressing the conformal dimensions of this mode in terms of the inverse temperature $\beta = 2 \pi R(\infty)$ treated as a free parameter \cite{Mertens:2015}, imposing the on-shell condition and looking at the bottom of the continuum ($p=0$) yields the inverse Hagedorn temperature \cite{Giveon_transition:2005}
\begin{equation}\label{eq:uncharged_hagedorn}
    \beta_{\text{\tiny H}}= 2 \pi \sqrt{4 - \frac{1}{k-2}}.
\end{equation}
Notably, the black hole temperature $T_{\text{\tiny BH}}=\frac{1}{2 \pi \sqrt{k}}$ never exceeds the Hagedorn temperature for any $k>\frac{9}{4}$ (where $\beta_{\text{\tiny H}}$ is real), and the two coincide only at $k=3$.

Analogously, the asymptotic mass of the winding mode is obtained by setting $p^2 = - m^2(\infty)$: 
\begin{equation}\label{eq:uncharged_mass_asymptotic}
m^2(\infty)=-4+ k + \frac{1}{k-2} =\frac{(k-3)^2}{k-2}.
\end{equation}
Consequently, $m^2(\infty) \geq 0$ for all $k>2$, with a double zero at $k=3$. The mode is never asymptotically tachyonic and becomes massless at $k=3$, reflecting the equivalent bound $T_{\text{\tiny BH}} \leq T_{\text{\tiny H}}$.

Alternatively, the asymptotic mass of the thermal scalar can be derived from the effective field theory of the winding condensate, obtained by dimensionally reducing the target-space action \eqref{eq:uncharged_target_action} along the thermal circle and adding the field $\chi$ of the singly wound strings \cite{Atick:1988, Chen:2022}. The details of this approach are provided in Appendix \ref{sec:thermal_action}. Here we reproduce the resulting effective action, keeping only the relevant terms:
\begin{equation}\label{eq:uncharged_condensate_action}
I_{\rm eff} = \frac{1}{2} \int_0^\infty d \rho \,\beta_{\text{\tiny BH}}(\rho) \,e^{-2 \Phi} \left(-4(\nabla\Phi)^2 +|\nabla\chi|^2+m^2 (\rho) |\chi|^2\right).
\end{equation}
In particular, the local mass reads
\begin{equation}
    m^2(\rho) = \frac{\beta^2_{\text{\tiny BH}}(\rho) - \beta^2_{\text{\tiny H, flat}}}{4 \pi^2},
\end{equation}
where $\beta_{\text{\tiny BH}}(\rho)$ denotes the local inverse black hole temperature
\begin{equation}\label{eq:uncharged_local_temp}
\beta_{\text{\tiny BH}}(\rho) = 2 \pi \sqrt{k} \tanh \left( \frac{\rho}{\sqrt{ k}} \right),
\end{equation}
and $\beta_{\text{\tiny H, flat}}=4 \pi$ is the inverse Hagedorn temperature in flat space. Crucially, the effect of the background dilaton can be absorbed via the field redefinition $\chi = e^{\Phi} \hat \chi$, which induces a shift in the local mass \cite{Chen:2021}
\begin{equation}\label{eq:uncharged_mass_shift_dilaton}
    m^2(\rho) \to m^2(\rho) + (\nabla \Phi)^2 - \nabla^2 \Phi.
\end{equation}
Since in the asymptotic region $\rho \to \infty$ the dilaton is linear ($\Phi \sim -V \rho$), the overall effect is to replace the flat space Hagedorn temperature with that of the linear dilaton background:
\begin{equation}\label{eq:asymptotic_mass_beta}
m^2 (\infty) = \frac{\beta_{\text{\tiny BH}}^2-\beta_{\text{\tiny H}}^2}{4\pi^2},
\end{equation}
in agreement with the worldsheet result \eqref{eq:uncharged_mass_asymptotic}. 

Moreover, solving the linearized equation of motion of the effective action in the asymptotic region gives the asymptotic profile of the winding condensate
\begin{equation}
    \hat \chi \sim e^{-m(\infty) \rho}, \qquad \rho \longrightarrow \infty,
\end{equation}
in agreement with the expectations from the FZZ duality \cite{Kazakov:2002, Hikida:2009}. As $k \to 3$, the profile of the winding condensate spreads out progressively until it is no longer normalizable, precisely at $k=3$. Furthermore, following the prescription in Appendix \ref{sec:thermal_action}, the leading contribution to the entropy of the winding condensate can be obtained from the $\beta$-derivative of the on-shell effective action \eqref{eq:uncharged_condensate_action}
\begin{equation} 
    S_{\rm w} \sim e^{- 2 \Phi_0} \left( \frac{1}{k-3}+ \dots \right),
\end{equation}
which diverges as $k \to 3$ \cite{Chen:2021}. Since the black hole contribution \eqref{eq:uncharged_classical_temp} stays finite at $k=3$, the divergence signals the breakdown of the description in terms of a localized winding condensate \cite{Brustein:2021}.

At the transition, the black hole dissolves into a gas of free strings with the same mass as the black hole \cite{Horowitz:1997, Giveon_transition:2005}. Since the free energy vanishes to leading order in the Hagedorn phase, the string entropy is given by $S_{\rm string}(M) = \beta_{\text{\tiny H}} M$, yielding
\begin{equation}\label{eq:uncharged_string_entropy}
    \begin{split}
        S_{\rm string}(M_{\text{\tiny BH}}) = 2 \pi M_{\text{\tiny BH}} \sqrt{4 - \frac{1}{k-2}} ,
    \end{split}
\end{equation}
which matches the black hole entropy \eqref{eq:uncharged_classical_temp} at $k=3$. More generally, $S_{\text{\tiny BH}} \geq S_{\rm string}$ for any $k >\frac{9}{4}$, with equality holding only at $k=3$. For $k<3$ the inequality still holds formally, but the black-hole description is no longer valid. 

Overall, the following picture emerges. The transition is driven by the level $k$ of the current algebra, which semiclassically parametrizes the cosmological constant of the asymptotic linear dilaton background. From the worldsheet perspective, as the transition point $k=3$ is approached, the winding state leaves the discrete part of the spectrum and reaches the bottom of the continuous part of the spectrum. Below the transition point, the winding states become non-normalizable, signaling the breakdown of the cigar interpretation of the $\frac{\SLR}{U(1)}$ coset. From the viewpoint of the asymptotic linear dilaton CFT, this transition occurs as the black hole temperature approaches the Hagedorn temperature of the system. Correspondingly, the winding condensate becomes massless at infinity, its profile grows non-normalizable towards the asymptotic region instead of being confined near the tip, and its entropy diverges. As discussed in the next subsection, this behavior reflects the progressive expansion of the stretched horizon region.

Although below the transition point the black hole temperature is still formally smaller than the Hagedorn temperature and the asymptotic winding mass remains positive, the black hole description itself breaks down. In this regime, the system is instead properly described in terms of weakly interacting, highly excited long strings. Crucially, precisely at the transition point, the black hole dissolves into a gas of fundamental strings with the same mass and entropy.

\subsection{Lorentzian coset}\label{sec:uncharged_lorentzian}

Having described the black hole/string transition using the Euclidean cigar, we now analyze the transition point from the Lorentzian perspective. The $\frac{\SLR}{U(1)}$ black hole in Lorentzian signature arises when the gauge group $U(1)$ is non-compact, corresponding to gauging the $J^1+\bar{J}^1$ spacelike current combination \eqref{eq:btz_charges} of the parent $\mathfrak{sl}_k(2, \mathbb R)$ algebra. Consequently, it is convenient to adopt the hyperbolic parametrization \eqref{eq:sl2_btz} for the group element $g \in \SLR$, on which the non-compact $U(1)$ subgroup acts via $g \to e^{2 \eta T^1} \,  g \, e^{2  \eta  T^1}$. The resulting gauged WZW action takes the form
\begin{equation}
    \begin{split}
        & S = \frac{k}{\pi} \int d^2 \sigma \, \Bigg(  - \sinh^2(\rho) \, \partial t \, \bar{\partial} t  + \partial \rho \, \bar{\partial} \rho + \cosh^2(\rho) \, \partial \theta \, \bar{\partial} \theta + \sinh^2(\rho) \left(\partial \theta \bar \partial t - \partial t \bar \partial \theta \right) \\
        & + 4 \cosh^2(\rho) \, \mathcal A \, \bar{\mathcal A} - 2 \left( \cosh^2(\rho) \, \bar{\partial} \theta + \sinh^2(\rho) \, \bar{\partial} t \right) \mathcal A - 2 \left( \cosh^2(\rho) \, \partial \theta - \sinh^2(\rho) \, \partial t \right) \bar{\mathcal A} \Bigg),
    \end{split}
\end{equation}
which is invariant under the gauge transformation
\begin{equation}
    \theta \to \theta + 2 \, \eta, \qquad \mathcal A \to \mathcal A + \partial \eta, \qquad \bar{\mathcal A} \to \bar{\mathcal A} + \bar{\partial} \eta.
\end{equation}
Integrating out the gauge field and imposing the gauge-fixing condition $\theta=0$ leads to the target-space geometry \eqref{eq:uncharged_2Dbh}.

To determine the worldsheet spectrum, we proceed as before, except that now $L_0^{U(1)_{\text{gauge}}}= \frac{(J^1_0)^2}{k}$. The gauge condition reads
\begin{equation}
    \left( J^1_0 + \bar J^1_0 \right)\ket{\rm state} = 0 \Longrightarrow \lambda + \bar \lambda=0,
\end{equation}
where $\lambda$ and $\bar \lambda$ denote the eigenvalues of $J_0^1$ and $\bar J_0^1$, respectively. From the target-space perspective, this condition corresponds to vanishing angular momentum, as the angular direction is gauged away. This is also consistent with the absence of winding modes in the Lorentzian black hole geometry, where no compact spatial circle exists for the string to wrap.

Using the BTZ spectrum \eqref{eq:btz_h} in the untwisted sector, and the definition of target-space energy $E=\lambda-\bar \lambda$, the worldsheet conformal dimensions are
\begin{equation}\label{eq:uncharged_spectrum_lorentzian}
    h = - \frac{j(j-1)}{k-2} - \frac{E^2}{4k} + N + h_{\rm int}, \qquad \bar h = - \frac{j(j-1)}{k-2} - \frac{E^2}{4k} + \bar N + \bar h_{\rm int}.
\end{equation}
This spectrum can also be formally obtained from the Euclidean spectrum \eqref{eq:uncharged_ws_spectrum} by setting $w=0$ and $\ell = i E$. Imposing the on-shell condition yields the target-space energy spectrum:
\begin{equation}\label{eq:uncharged_energy}
    E =  \pm 2\sqrt{k} \, \sqrt{- \frac{j(j-1)}{k-2}  + N + h_{\rm int} - 1}.
\end{equation}
This is the energy conjugate to the time coordinate $t$ in \eqref{eq:uncharged_2Dbh}. The physical energy $E'$ measured by an asymptotic observer is obtained by stripping away the $\sqrt{k}$ prefactor, and it is conjugate to the proper time coordinate $\tau=\sqrt{k}t$.

To characterize the states, we need to determine their behavior in the asymptotic region.
A vertex operator of spin $j$ and physical energy $E'$ behaves asymptotically as \cite{Dijkgraaf:1992, Giveon:2015}
\begin{equation}\label{eq:vertex_operator}
    \mathcal V_{j,E'} \xrightarrow[]{\rho \to \infty} e^{-iE' \tau} \left( A\, e^{2 V (j-1) \rho} + B\, e^{-2 V j \rho} \right),
\end{equation}
where the ratio $B/A$ is the reflection coefficient of the black hole as seen from the asymptotic linear-dilaton region \cite{Teschner:1999, Dijkgraaf:1992, Giveon:2015, Giveon2:2016}. By considering the continuous representations $j=\frac{1}{2}+is$ and defining 
\begin{equation}
    \mathcal M^2 = 4(N + h_{\rm int} - 1), \qquad V^2 = \frac{1}{k-2}, \qquad p=2Vs,
\end{equation}
the energy spectrum takes the form
\begin{equation}
    E'^2 = \mathcal M^2 + p^2 + V^2,
\end{equation}
which is the dispersion relation for a particle of mass $\mathcal M$ and momentum $p$ in a linear dilaton background with gap $V$. The corresponding vertex operator behaves as $\mathcal V \propto e^{-V \rho} e^{\mp ip\rho}$, representing $\delta$-normalizable plane waves that reach infinity. They are the asymptotic states of the throat that carry flux to and from infinity; a single vertex operator describes an incoming radial wave along with its reflected wave, while the transmitted fraction crosses the future event horizon. 

On the other hand, for discrete representations $\frac12<j<\frac{k-1}{2}$ the energy takes continuous values inside the window
\begin{equation}
    \mathcal M^2 - \frac{(k-1)(k-3)}{k-2} < E'^2 < \mathcal M^2 + V^2.
\end{equation}
In contrast to the Euclidean coset, both $\mathcal D^+_j$ and $\mathcal D^-_j$ must be included: the Lorentzian spectrum contains only the untwisted sector, so the spectral flow isomorphism $\mathcal{D}_j^{+,w} \simeq \mathcal{D}^{-,w+1}_{\frac{k}{2}-j}$ is not available. Since the energy depends on $j$ only through the Casimir, the two series give the same energies and simply double the degeneracy. Moreover, the above domain splits into two physically distinct regimes:
\begin{itemize}
    \item the window $\frac12<j\le1$ ($\mathcal M^2 \le E'^2<\mathcal M^2+V^2$) contains states with energy above the rest mass $\mathcal M$. In flat space they would escape freely to infinity; here they are confined by the asymptotic linear dilaton potential gap $V$; 
    \item the window $1<j<\frac{k-1}{2}$ ($|E'|< \mathcal M$) contains states that could not reach spatial infinity even in the absence of the dilaton gap; they are bound by the gravitational potential of the black hole. It is natural to interpret these states as horizon-trapped. 
\end{itemize}
In both cases, normalizability at infinity with respect to the measure $e^{-2\Phi} \sim e^{2 V \rho}$ selects the decaying branch $e^{-2jV\rho}$, as the branch $e^{2 V(j-1) \rho}$ is non-normalizable for any $j > \frac{1}{2}$. Because the energy spectrum remains continuous, these states are only $\delta$-normalizable and do not form discrete bound states.
 
Examining the transition point from the Lorentzian perspective reveals two features. Firstly, at the critical threshold $k=3$, the window $1<j<\frac{k-1}{2}$ closes, causing the horizon-trapped states to disappear. Heuristically, this can be understood by recalling that the spectral flow gives rise to the isomorphism $\mathcal{D}_1^{+,0} \simeq \mathcal{D}^{-,1}_{\frac{k}{2}-1}$. Under this map, the Euclidean winding state $w=1$ and $j= \frac{k}{2} -1$ is related to the unflowed state with $w=0$ and $j=1$, which is exactly the threshold separating trapped from untrapped states. This suggests that the Lorentzian coset encodes information about the winding condensate despite lacking explicit winding sectors. The condition $1<\frac{k-1}{2}$ for the trapped states to exist is identical to the normalizability condition $\frac{1}{2}<\frac{k-2}{2}$ for the Euclidean winding condensate \eqref{eq:uncharged_norm_states}, with both conditions breaking down at $k=3$. By contrast, states in the dilaton-gap window $\frac{1}{2}<j\leq 1$ persist, as they are features of the dilaton throat rather than of the black hole itself. Similarly, the scattering states are unaffected.

Secondly, the transition is also reflected in the geometry of the stretched horizon, defined as the spatial region where the local Hawking temperature exceeds the Hagedorn temperature \cite{Susskind:1993, Giveon:2006}. Upon using \eqref{eq:uncharged_local_temp}, the condition $T_{\text{\tiny BH}}(\rho) \gtrsim T_{\text{\tiny H}}$ becomes
\begin{equation}
    \sqrt{k} \, \tanh \left( \frac{\rho}{ \sqrt{k}} \right) \lesssim \sqrt{4-\frac1{k-2}}.
\end{equation}
For large values of $k$, the typical size of the stretched horizon is $\delta \rho \approx  2$. However, as $k$ approaches the transition threshold, $\tanh \left(\frac{\delta \rho}{\sqrt{k}} \right) \to 1$ and the typical size of the stretched horizon diverges $\delta \rho \to \infty$, filling out all space. This behavior serves as the direct Lorentzian analogue of the Euclidean winding condensate spreading across the entire space and becoming non-normalizable at $k=3$.

This completes the analysis of the black hole/string transition for the uncharged $\frac{\SLR}{U(1)}$ black hole from both the Euclidean and Lorentzian viewpoints. In the following section, we consider the extension of this framework to the charged $\frac{\SLR \times U(1)_x}{U(1)}$ black hole.

\section{Charged black hole}\label{sec:charged}

The previous analysis for the $\frac{\SLR}{U(1)}$ black hole extends naturally to the charged $\frac{\SLR \times U(1)_x}{U(1)}$ background. We examine both the Euclidean cigar and Lorentzian black hole formulations. Following the canonical quantization of the coset, we analyze the black hole/string transition in each framework. In both instances, the critical threshold $k=3$ proves to be entirely charge-independent, allowing the key features of the uncharged 2D black hole analysis to carry over directly.

\subsection{Euclidean cigar}\label{sec:charged_euclidean_spectrum}

The relevant low-energy string effective action in three spacetime dimensions is \cite{Horowitz:1993}
\begin{equation}
    I_{(3)} = \frac{1}{2} \int d^3 x \, \sqrt{-g} \,  e^{-2\Phi} \left( \mathcal R  + 4 \left( \nabla \Phi \right)^2 - \frac{1}{12} H^2  + \frac{4}{k} \right),
\end{equation}
where $H$ is the field strength of the corresponding two-form $B$-field. A family of solutions of the equations of motion of the above action is given by
\begin{equation}\label{eq:3dmetric}
    \begin{split}
        ds_{(3)}^2 & =  - \frac{k}{\coth^2(\rho) -a^2} d t^2 + k d \rho^2 + d x^2 + \frac{2 \sqrt{k} \, a}{\coth^2(\rho)-a^2} dt \, dx, \\
        B &=\frac{\sqrt{k} \, a}{\coth^2(\rho)-a^2} \ d x\wedge  d t, \\
        \Phi&=\Phi_0-\frac{1}{2}\ln \left( \cosh^2(\rho)-a^2\sinh^2(\rho) \right),
    \end{split}
\end{equation}
where $t, \, x \in \mathbb{R}$, $\rho \geq 0$, and $a$ is an arbitrary constant in the range $0 \leq a < 1$ related to the gauging parameters of the underlying worldsheet CFT. The above classical solution represents a 3D boosted black string belonging to the same family of black string solutions introduced in \cite{Horne:1992, Sfetsos:1993}. Compactifying the $x$-direction on a circle of radius $ R_x$, the dimensional reduction of the solution ($\ref{eq:3dmetric}$) yields \cite{Chen:2022}
\begin{equation} \label{eq:2Dbh}
    \begin{aligned}
        ds_{(2)}^2 &= k \left(-\left(\frac{\coth(\rho)}{\coth^2(\rho)-a^2}\right)^2dt^2 + d \rho^2\right), \\
        A_1 &=\frac{\sqrt{k} \, a}{\coth^2(\rho)-a^2}dt, \\
        \Phi&=\Phi_0-\frac{1}{2}\ln \left( \cosh^2(\rho)-a^2\sinh^2(\rho) \right).
    \end{aligned}
\end{equation}
It is well known that this background represents a charged 2D black hole \cite{McGuigan:1992, Giveon:2003}, where the gauge field $A_1$ is associated with the momentum charge in the $x$-direction. Moreover, upon dimensional reduction of the $B$-field we get another gauge field
\begin{equation}\label{eq:second_field}
    A_2 = \frac{\sqrt{k} \, a}{\coth^2(\rho)-a^2}dt,
\end{equation}
which measures the winding charge in the $x$-direction. Therefore, this 2D black hole carries both momentum and winding charge around the compactified circle in equal amounts. Equivalently, the black hole is charged only under the left-moving combination 
\begin{equation}\label{eq:gauge_field_comb}
    A=A_1 + A_2, \qquad \bar A = A_1 - A_2 = 0.
\end{equation}
This is not an extra choice, and on the worldsheet it reflects the fact that the gauging acts only on the left-moving sector. In particular, if we define the background momentum and winding charges that source the gauge fields $A_1$ and $A_2$ by $Q_p$ and $Q_w$, the background couples to the combinations \eqref{eq:gauge_field_comb} with $U(1)$ charges given by
\begin{equation}\label{eq:back_charges}
    u_{\text{\tiny BH}} = \frac{Q_p}{R_x} + Q_w R_x, \qquad \bar u_{\text{\tiny BH}} = \frac{Q_p}{R_x} - Q_w R_x.
\end{equation}
They are conjugate to the chemical potentials $\mu_w=a R_x$ and $\mu_p=a/R_x$, and the thermodynamic analysis of Appendix \ref{sec:alpha_corrections} gives
\begin{equation}
    Q_p = \frac{R_x a e^{-2 \Phi_0}}{\sqrt{k}}, \qquad Q_w = \frac{a e^{-2\Phi_0}}{R_x \sqrt{k}}.
\end{equation}
The statement $\bar A = 0$ sets $\bar u_{\text{\tiny BH}} = 0$, i.e. $Q_p = Q_w R_x^2$, and the macroscopic black hole charge is the left-moving charge of the background: $Q_{\text{\tiny BH}} = u_{\text{\tiny BH}} = 2 \sqrt{Q_p Q_w}$.

Regardless of its origin, the black hole in ($\ref{eq:2Dbh}$) admits an interpretation as the 2D analogue of the 4D Reissner-Nordstrom black hole \cite{Giveon:2003, McGuigan:1992}. Upon the change of coordinates 
\begin{equation} \label{eq:change_coord}
    v \, = \, \frac{2 \, t}{1-a^2}, \qquad r \, = \, \frac{2 \, e^{-2 \Phi}}{\sqrt{k}},
\end{equation}
the black hole ($\ref{eq:2Dbh}$) takes the form 
\begin{equation}\label{eq:2d_rn}
    \begin{split}
        d s^2_{(2)} &=  \frac{k}{4} \left( - f(r) \, dv^2 + \frac{d r^2}{r^2 \, f(r)} \right), \qquad f(r) \, = \, 1 - \frac{2 \, M_{\text{\tiny BH}}}{r} + \frac{Q_{\text{\tiny BH}}^2}{r^2}, \\
         A_1  &  =  \frac{\sqrt{k}}{2} \, Q_{\text{\tiny BH}} \, \left( \frac{1}{r_+} - \frac{1}{r} \right) \, dv, \\
         \Phi & = - \frac{1}{2} \, \ln \left( \frac{\sqrt{k} \, r}{2} \right).
    \end{split}
\end{equation}
The corresponding causal structure has been analyzed in detail in \cite{Giveon:2003}. The singularity is located at $r=0$ and the inner and outer horizons are
\begin{equation}\label{eq:horizon}
    r_\pm \, = M_{\text{\tiny BH}} \, \pm \, \sqrt{M_{\text{\tiny BH}}^2 - Q_{\text{\tiny BH}}^2} \, \Longrightarrow \,
    \begin{cases}
        r_+ = \frac{Q_{\text{\tiny BH}}}{a}, \\
        r_- = Q_{\text{\tiny BH}}\,a,
    \end{cases}
\end{equation}
whereas the ADM mass and charge are given by
\begin{equation}\label{eq:mass}
    M_{\text{\tiny BH}} = \frac{e^{-2 \Phi_0}}{\sqrt{k}} \, (1 + a^2), \qquad Q_{\text{\tiny BH}}=  \frac{2 \, a \, e^{-2 \Phi_0}}{\sqrt{k}}.
\end{equation}
Applying the standard semiclassical analysis, one finds that the Hawking temperature and the chemical potential of the black hole are \cite{Nappi:1992, Giveon:2004}
\begin{equation} \label{eq:classical_temp}
    T_{\text{\tiny BH}}= \frac{1-a^2}{2 \pi \sqrt{k}}, \qquad \mu = a,
\end{equation}
while the classical entropy takes the form
\begin{equation}\label{eq:classical_entropy}
    S_{\text{\tiny BH}} (M_{\text{\tiny BH}}, Q_{\text{\tiny BH}}) = \pi \, \sqrt{k} \, \left( M_{\text{\tiny BH}} + \sqrt{M_{\text{\tiny BH}}^2 - Q_{\text{\tiny BH}}^2} \right) = 2 \pi e^{-2\Phi_0}.
\end{equation} 
Note that the entropy of the charged black hole is identical to that of the uncharged case \eqref{eq:uncharged_classical_temp}. As explicitly shown in Appendix \ref{sec:alpha_corrections}, this is no coincidence: the charged black hole \eqref{eq:2Dbh} is obtained from the uncharged seed \eqref{eq:uncharged_2d_rn} via a solution-generating map specifically engineered to preserve the entropy. In that appendix, we also use this map to derive the complete $1/k$-corrected charged geometry from its uncharged counterpart.

Naively, at extremality $a \to 1$, one has $M_{\text{\tiny BH}}=Q_{\text{\tiny BH}}$ and the horizon ($\ref{eq:horizon}$) becomes degenerate. As a consequence, the temperature vanishes, whereas the entropy and the chemical potential approach finite values $\pi \sqrt{k}\,Q_{\text{\tiny BH}}$ and $1$, respectively. However, the coordinate transformation \eqref{eq:change_coord} becomes ill-defined in the limit $a \to 1$, so only the near-extremal limit can be reliably analyzed. In what follows, we set aside the extremal case and postpone its discussion to Section \ref{sec:extremality}.

From the worldsheet point of view, the Euclidean black hole is obtained by starting from the $\SLR \times U(1)_x$ WZW model and gauging a compact $U(1)$ group acting as \cite{Giveon:2003, Toni:2026}
\begin{equation}\label{eq:gauging_euclidean}
    \left( g, \, x_{\text{\tiny L}}, \, x_{\text{\tiny R}} \right) \longrightarrow \left(e^{2 \epsilon_{\text{\tiny L}} \eta T^3} \,  g \, e^{2  \epsilon_{\text{\tiny R}} \eta  T^3}, \, x_{\text{\tiny L}} - i \epsilon \eta, \, x_{\text{\tiny R}}  \right).
\end{equation}
Note that the extra boson is charged only in the left-moving sector; the relative conventions are collected in Appendix \ref{sec:free_boson}. Using the KAK parametrization \eqref{eq:sl2_ads3} for $g \in \SLR$, the relevant conserved currents are built out of \eqref{eq:sl2_charges} and read
\begin{equation}
\begin{split}
    J_{\text{gauge}} & = k \left( \cosh^2 (\rho) \, \partial t - \sinh^2(\rho) \, \partial \theta \right)  \epsilon_{\text{\tiny L}}  - i \epsilon \partial x, \\ \bar{J}_{\text{gauge}} & = k \left( \cosh^2(\rho) \,\bar{\partial} t + \sinh^2(\rho) \, \bar{\partial} \theta \right)  \epsilon_{\text{\tiny R}}.
\end{split}
\end{equation}
Then, the gauged action reads
\begin{equation}
    \begin{split}
        S = \frac{k}{\pi} \int d^2 \sigma \, \Bigg( & - \cosh^2(\rho) \, \partial t \, \bar{\partial} t  + \partial \rho \, \bar{\partial} \rho + \sinh^2(\rho) \, \partial \theta \, \bar{\partial} \theta + \sinh^2(\rho) ( \partial \theta \bar{\partial} t - \partial t \bar{\partial} \theta ) \\
        & - 2\epsilon_{\text{\tiny R}}(\epsilon_{\text{\tiny R}}+\epsilon_{\text{\tiny L}} \cosh(2\rho)) \, \mathcal A \, \bar{\mathcal A} + 2 \epsilon_{\text{\tiny R}} \left( \cosh^2(\rho) \, \bar{\partial} t + \sinh^2(\rho) \, \bar{\partial} \theta \right) \mathcal A \\
        & + 2 \epsilon_{\text{\tiny L}} \left( \cosh^2(\rho) \, \partial t - \sinh^2(\rho) \, \partial \theta \right) \bar{\mathcal A} + \frac{1}{k} \partial x \left( \bar \partial x - 2i \epsilon \bar{\mathcal A} \right)\Bigg),
    \end{split}
\end{equation}
which is invariant under the gauge transformations
\begin{equation}
\begin{split}
    t \to t - \eta ( \epsilon_{\text{\tiny L}} +  \epsilon_{\text{\tiny R}}), & \qquad  x_{\text{\tiny L}} \to x_{\text{\tiny L}} - i \epsilon \eta, \qquad \theta \to \theta + \eta( \epsilon_{\text{\tiny R}}- \epsilon_{\text{\tiny L}}), \\
    &\mathcal A \to \mathcal A - \partial \eta, \qquad \bar{\mathcal A} \to \bar{\mathcal A} - \bar{\partial} \eta,
    \end{split}
\end{equation}
provided the chiral anomaly cancellation condition is satisfied:
\begin{equation}\label{eq:gauge_anomaly}
    k \epsilon_{\text{\tiny L}}^2 + \epsilon^2 = k \epsilon_{\text{\tiny R}}^2.
\end{equation}
We fix the overall gauge normalization by setting $\epsilon_{\text{\tiny R}}=1$, which yields $\epsilon = \sqrt{k(1-\epsilon^2_{\text{\tiny L}})}$. Integrating out the gauge field and imposing the gauge-fixing condition $t=0$ reproduces the analytic continuation of the 3D geometry \eqref{eq:3dmetric} and 2D black hole \eqref{eq:2Dbh} upon dimensional reduction, with the identifications
\begin{equation}\label{eq:identification_lambda_a}
    \epsilon_{\text{\tiny L}} = \frac{1-a^2}{1+a^2}, \qquad \epsilon =\frac{2 \sqrt{k}a}{1+a^2}.
\end{equation}

From the algebraic point of view, the overall central charge is $c_{\text{coset}} = \frac{3k}{k-2}$; as usual, we couple the overall coset to an internal CFT to ensure overall consistency: $c_{\text{coset}} +c_{\text{int}} = 26$. Since the total Virasoro generator on the worldsheet is
\begin{equation}
     L_0 = L_0^{SL(2)} + L_0^{U(1)_x} - L_0^{U(1)_{\text{gauge}}} + L_0^{\text{int}}, 
\end{equation}
the worldsheet spectrum reads
\begin{equation}
\begin{split}
    h = -\frac{j (j-1)}{k-2} -m w -\frac{k w^2}{4} +N +h_{\text{int}} - \frac{u^2_{\text{gauge}}}{4}+ \frac{u^2}{4}, \\ 
    \bar h = -\frac{j (j-1)}{k-2} - \bar m w -\frac{k w^2}{4} + \bar{N} +\bar h_{\text{int}} - \frac{\bar u^2_{\text{gauge}}}{4} + \frac{\bar u^2}{4},
    \end{split}
\end{equation}
where $u$ and $\bar u$ are the momenta of $x_{\text{\tiny L}}$ and $x_{\text{\tiny R}}$, respectively. 
In general, we can parametrize the charges $u$ and $\bar u$ as 
\begin{equation}
    u = \frac{\mathfrak{p}}{R_x} + \mathfrak{w} R_x, \qquad \bar u = \frac{\mathfrak{p}}{R_x} - \mathfrak{w} R_x,
\end{equation}
where $(\mathfrak{p}, \mathfrak{w}) \in \mathbb Z^2$ are the momentum and the winding number along the $U(1)_x$ worldsheet direction.
Imposing the gauge condition
\begin{equation}
    \left( J_{\text{gauge}} + \bar{J}_{\text{gauge}} \right) \ket{\rm state} =0 \Longrightarrow \epsilon_{\text{\tiny L}} \left( m+ \frac{kw}{2} \right)+  \bar{m} + \frac{kw}{2} - i \epsilon \frac{u}{2} =0,
\end{equation}
and using $\ell = m - \bar m \in \mathbb Z$ yields the following expressions for $m$ and $\bar m$:
\begin{equation}
    m + \frac{kw}{2} = \frac{(1+a^2)\ell}{2} + \frac{i \sqrt{k} a u}{2}, \qquad \bar m + \frac{kw}{2} = -\frac{(1-a^2)\ell}{2} + \frac{i \sqrt{k} a u}{2}.
\end{equation}
Finally, upon identifying $L_0^{U(1)_{\text{gauge}}}  = - \frac{(J_{\text{gauge}})^2}{k}$, the worldsheet spectrum becomes
\begin{equation}\label{eq:charged_ws_spectrum}
    \begin{split}
    h = &- \frac{j(j-1)}{k-2} + \frac{(1-a^2)^2 \ell^2}{4 k} - \frac{(1+a^2)\ell w}{2} + \frac{k w^2}{4} + N + h_{\text{int}}  + \frac{(1- a^2)u^2}{4} \\
    & - \frac{iau}{2\sqrt{k}} \left((1-a^2) \ell +   k w\right) , \\[5pt]
    \bar h = & -\frac{j (j-1)}{k-2} + \frac{(1-a^2)^2 \ell^2}{4 k} + \frac{(1-a^2)\ell w}{2} + \frac{k w^2}{4} + \bar N + \bar h_{\text{int}} + \frac{\bar u^2}{4} - \frac{a^2u^2}{4} \\
    & - \frac{iau}{2\sqrt{k}} \left((1-a^2) \ell +   k w\right) , 
    \end{split}
\end{equation}
which smoothly reduces to the uncharged spectrum \eqref{eq:uncharged_ws_spectrum} in the limit $a \to 0$, up to the decoupled boson. The corresponding level matching condition reads $\ell w= \mathfrak{w} \mathfrak{p} + (N+ h_{\rm int})-(\bar N+\bar h_{\rm int})$. These expressions reproduce the spectrum recently obtained in \cite{Li:2026} via path integral methods.

Applying the same spectral analysis as in the uncharged case, we find that the uncharged winding states $w=\pm 1$, $\ell = u=\bar u= N=h_{\rm int}=0$ leave the discrete part of the spectrum $\frac{1}{2}<j<\frac{k-1}{2}$ at $k=3$ and reach the bottom of the continuum. Importantly, both $h$ and $\bar h$ are $a$-independent for states with $\ell=u=\bar u=0$. Consequently, the threshold $k=3$ remains exact for any value of the chemical potential. As shown below, this feature is further corroborated by the behavior of the winding condensate.

As in the uncharged case, to analyze the thermodynamic properties of the charged coset, we consider the asymptotic CFT \cite{Giveon:2006}. In the asymptotic region $\rho \to \infty$, the classical geometry becomes
\begin{equation}
    \begin{split}
        ds^2 \sim  \, R^2(\infty) d \theta^2 + d \rho^2, \qquad A \sim  - i a R(\infty) d\theta, \qquad \Phi \sim   -V \rho,
    \end{split}
\end{equation}
where the asymptotic radius is
\begin{equation}\label{eq:charged_radius}
R(\infty)=\frac{\sqrt{k}}{1-a^2}.
\end{equation}
Note that we have performed the usual rescaling $\rho \to \rho/\sqrt{k}$. On the worldsheet, this semiclassical geometry corresponds to the free CFT $\mathbb R_\rho \times \mathbb{S}^1_\infty \times U(1)_x$ with a linear dilaton background and a Wilson loop induced by the asymptotic gauge field. Since the overall central charge is $c_{\text{bdy}} = 3 + 6 V^2$, the dilaton gradient reads $V =\frac{1}{\sqrt{k-2}}$. An alternative derivation based on the $1/k$-corrected geometry is provided in Appendix \ref{sec:alpha_corrections}.

An arbitrary state of this asymptotic CFT has momentum $\ell$ and winding $w$ around $\mathbb{S}^1_\infty$, and internal $U(1)_x$ charges $u$ and $\bar u$. The corresponding vertex operators are
\begin{equation}
\mathcal{V}_{p,\ell,w,u, \bar u} \sim e^{(-V + ip) \rho}\,e^{ip_{\text{\tiny L}}\theta_{\text{\tiny L}}+ip_{\text{\tiny R}} \theta_{\text{\tiny R}}} e^{i p_{x} x_{\text{\tiny L}}}e^{i \bar u x_{\text{\tiny R}}},
\end{equation} 
whose conformal dimensions read
\begin{equation}\label{eq:charged_asymptotic_dim}
h_{p,\ell,w,u} =h_{\Phi} + \frac{p_{\text{\tiny L}}^2}{4} + \frac{p_{x}^2}{4} + N + h_{\rm int}, \qquad \bar{h}_{p,\ell,w,\bar u} = \bar h_{\Phi} + \frac{p_{\text{\tiny R}}^2}{4} + \frac{\bar u^2}{4} + \bar N + \bar h_{\rm int} .
\end{equation}
The dilaton contributions $h_{\Phi}$ and $\bar h_{\Phi}$ are given by \eqref{eq:dilaton_charge}, whereas the momenta along $\mathbb{S}^1_\infty$ and $U(1)_x$ take the form \cite{Polchinski:2007}
\begin{equation}\label{eq:charged_mom_asympt}
p_{\text{\tiny L,R}} = \frac{\ell}{R(\infty)} - i u a + w a^2 R(\infty) \pm w R(\infty),\qquad p_{x}= u + 2i wa R(\infty).
\end{equation}
Intuitively, the non-trivial Wilson loop shifts both $\mathbb{S}^1_\infty$ momenta while introducing an additional contribution to $p_x$ beyond $u$.

As usual, we determine the Hagedorn temperature by considering the conformal dimension \eqref{eq:charged_asymptotic_dim} of the winding mode $w=1$, $\ell=u=N=h_{\rm int}=0$ as a function of the inverse temperature $\beta = 2 \pi R(\infty)$, treating $\beta$ as an adjustable parameter at fixed chemical potential $a$. Imposing the on-shell condition at $p=0$ yields \cite{Giveon:2006}
\begin{equation}\label{eq:charged_hagedorn}
    \beta_{\text{\tiny H}}(a) = \frac{2 \pi}{1-a^2} \sqrt{4 - \frac{1}{k-2}}.
\end{equation}
The Hagedorn temperature depends explicitly on the chemical potential as $\beta_{\text{\tiny H}} (a) = \frac{\beta_{\text{\tiny H}}(0)}{1-a^2}$, where $\beta_{\text{\tiny H}}(0)$ is the inverse Hagedorn temperature of the uncharged black hole \eqref{eq:uncharged_hagedorn}. Notably, the Hagedorn temperature equals the black hole temperature \eqref{eq:classical_temp} for $k=3$, regardless of the value of the chemical potential $a$, providing further confirmation that the critical threshold $k=3$ remains exact regardless of the charge.

We now turn to computing the asymptotic mass of the winding mode. In the charged case, this analysis is more subtle because a priori the mass cannot be identified with the dilaton momentum as in the uncharged setup, since $p_{x} \neq 0$ even when the charge $u$ vanishes. Overall,
the net effect of the Wilson loop is encoded in the asymptotic effective radius $R^2_{\text{eff}} (\infty)$, defined as the magnitude of the momentum vector along $\mathbb S^1_{\infty} \times U(1)_{x}$:
\begin{equation}\label{eq:pnorm}
p_{\text{\tiny L}}^2+p_{x}^2=p_{\text{\tiny R}}^2 \xrightarrow[]{\ell \, =\, u \, =\, 0, \, w\, = \,1} R^2_{\rm eff} (\infty) = R^2(\infty) (1-a^2)^2= k.
\end{equation}
The asymptotic effective radius thus isolates the geometric radius with the effect of the chemical potential stripped away, identically matching the asymptotic radius of the uncharged cigar geometry.
Consequently, imposing the on-shell condition on the relevant conformal dimension $h_{p,0, 1,0}$ and identifying $m^2(\infty) = -p^2$ yields \cite{Giveon:2006}
\begin{equation}\label{eq:charged_mass}
m^2(\infty)=-4+ k + \frac{1}{k-2} =\frac{(k-3)^2}{k-2},
\end{equation}
identical to the uncharged result \eqref{eq:uncharged_mass_asymptotic}. Although the Wilson loop introduces an additional momentum along the internal $U(1)_x$ direction, it is exactly compensated by an equal and opposite shift in the $\mathbb S^1_{\infty}$ momentum, leaving the effective radius felt by the string unchanged. 

The charge independence of $m^2(\infty)$ follows from the structure of the charged black hole itself, as made explicit by the $1/k$-corrected geometry derived in Appendix \ref{sec:alpha_corrections}. Asymptotically, the charged dilaton coincides with the uncharged one up to an additive constant, and the dilaton-induced shift of the winding mass is charge-independent. Consequently, the effective thermal action for the winding condensate carries over directly from the uncharged case upon replacing the local inverse temperature with the local inverse effective temperature, associated with the local effective radius. As explicitly shown in Appendix \ref{sec:alpha_corrections}, we obtain
\begin{equation}\label{eq:charged_eff_temp}
    \beta_{\text{\tiny BH, eff}}(\rho) = 2 \pi \sqrt k \,\tanh \left( \frac{\rho}{\sqrt{k}}\right),
\end{equation}
which precisely matches the local inverse temperature of the uncharged black hole \eqref{eq:uncharged_local_temp}. Once again, the charge independence of the local effective radius is a consequence of the structure of the solution-generating technique, which is explicitly designed to leave the winding condensate invariant.

Finally, at the transition point, the black hole dissolves into a gas of fundamental strings with the same mass and charge. The corresponding string entropy is $S_{\rm string}(M,Q) = \beta_{\text{\tiny H}}(a) (M - \mu Q)$. Expressing the combination of mass and charge using the black hole parameters in \eqref{eq:classical_temp} and \eqref{eq:mass} as
\begin{equation}
    M_{\text{\tiny BH}} - \mu Q_{\text{\tiny BH}} = \frac{1-a^2}{2}\left( M_{\text{\tiny BH}} + \sqrt{M_{\text{\tiny BH}}^2 - Q_{\text{\tiny BH}}^2} \right),
\end{equation}
the string entropy evaluates to
\begin{equation}
    \begin{split}
        S_{\rm string}(M_{\text{\tiny BH}}, Q_{\text{\tiny BH}}) = \pi \sqrt{4 - \frac{1}{k-2} } \left(M_{\text{\tiny BH}} + \sqrt{M_{\text{\tiny BH}}^2 - Q_{\text{\tiny BH}}^2} \right),
    \end{split}
\end{equation}
which matches the black hole entropy \eqref{eq:classical_entropy} exactly at $k=3$. Notably, at the critical threshold $k=3$, both the above string entropy and the black hole entropy \eqref{eq:classical_entropy} are identical to their respective uncharged counterparts \eqref{eq:uncharged_string_entropy} and \eqref{eq:uncharged_classical_temp}, further confirming that the black hole/string transition in 2D is entirely independent of the charge.

\subsection{Lorentzian coset}\label{sec:charged_lorentzian}

Having described the charged Euclidean cigar, we now turn to the Lorentzian perspective. In parallel with the Euclidean case, the discussion of the black hole/string transition for the charged Lorentzian black hole closely resembles that of the uncharged model.

The Lorentzian $\frac{\SLR \times U(1)_x}{U(1)}$ black hole is obtained by choosing a non-compact $U(1)$ gauge group acting as \cite{Giveon:2003}
\begin{equation}\label{eq:gauging_lorentzian}
    \left( g, \, x_{\text{\tiny L}}, \, x_{\text{\tiny R}} \right) \longrightarrow \left(e^{2 \epsilon_{\text{\tiny L}} \eta T^1} \,  g \, e^{2 \epsilon_{\text{\tiny R}} \eta  T^1}, \, x_{\text{\tiny L}} + \epsilon \eta, \, x_{\text{\tiny R}} \right).
\end{equation}
Adopting the hyperbolic parametrization \eqref{eq:sl2_btz} for $g \in \SLR$, the relevant gauge currents are
\begin{equation}
\begin{split}
    J_{\text{gauge}} & = k \left( \cosh^2 (\rho) \, \partial \theta - \sinh^2(\rho) \, \partial t \right) \epsilon_{\text{\tiny L}} + \epsilon \partial x, \\ \bar{J}_{\text{gauge}} & =  k \left( \cosh^2(\rho) \,\bar{\partial} \theta + \sinh^2(\rho) \, \bar{\partial} t \right) \epsilon_{\text{\tiny R}}.
    \end{split}
\end{equation}
The gauged WZW action
\begin{equation}\label{eq:charged_action}
    \begin{split}
        S = \frac{k}{\pi} \int d^2 \sigma \, \Bigg( & - \sinh^2(\rho) \, \partial t \, \bar{\partial} t  + \partial \rho \, \bar{\partial} \rho + \cosh^2(\rho) \, \partial \theta \, \bar{\partial} \theta + \sinh^2(\rho) \left(\partial \theta \bar \partial t - \partial t \bar \partial \theta \right) \\
        &+ 2\epsilon_{\text{\tiny R}}(\epsilon_{\text{\tiny R}}+ \epsilon_{\text{\tiny L}} \cosh(2\rho)) \, \mathcal A \, \bar{\mathcal A} - 2 \epsilon_{\text{\tiny R}} \left( \cosh^2(\rho) \, \bar{\partial} \theta + \sinh^2(\rho) \, \bar{\partial} t \right) \mathcal A \\
        & - 2 \epsilon_{\text{\tiny L}} \left( \cosh^2(\rho) \, \partial \theta - \sinh^2(\rho) \, \partial t \right) \bar{\mathcal A} + \frac{1}{k} \partial x\left( \bar \partial x - 2 \epsilon \bar{\mathcal A}\right)\Bigg)
    \end{split}
\end{equation}
is invariant under the gauge transformation
\begin{equation}
\begin{split}
    \theta \to \theta +  \eta (\epsilon_{\text{\tiny L}}+\epsilon_{\text{\tiny R}}), \qquad  & t \to t + \eta (\epsilon_{\text{\tiny L}} -\epsilon_{\text{\tiny R}}), \qquad x_{\text{\tiny L}} \to x_{\text{\tiny L}} + \epsilon \eta, \\
    \mathcal A \to & \mathcal A + \partial \eta, \qquad \bar{\mathcal A} \to \bar{\mathcal A} + \bar{\partial} \eta,
    \end{split}
\end{equation}
provided that the anomaly cancellation condition is satisfied. Integrating out the gauge field and imposing the gauge-fixing condition $\theta=0$ yields the 3D geometry \eqref{eq:3dmetric} and the 2D geometry \eqref{eq:2Dbh} upon identifying
\begin{equation}
    \epsilon_{\text{\tiny L}} = \frac{1-a^2}{1+a^2}, \qquad \epsilon_{\text{\tiny R}} = 1, \qquad \epsilon = -\frac{2 \sqrt{k}a}{1+a^2}.
\end{equation}

On the algebraic side, exploiting the gauge condition
\begin{equation}
    \left( J_{\text{gauge}} + \bar{J}_{\text{gauge}} \right) \ket{\rm state} =0 \Longrightarrow \epsilon_{\text{\tiny L}} \lambda +  \bar{\lambda} + \epsilon \frac{u}{2} =0,
\end{equation}
and the definition of the target-space energy $E=\lambda - \bar \lambda$, the worldsheet spectrum reads
\begin{equation}\label{eq:charged_lorentzian_spectrum}
    \begin{split}
        h &= -\frac{j(j-1)}{k-2} - \frac{1}{4}\left( \frac{E(1-a^2)}{\sqrt{k}} - a u \right)^2 +  N + h_{\rm int} + \frac{u^2}{4} , \\
        \bar h & = -\frac{j(j-1)}{k-2} - \frac{1}{4}\left( \frac{E(1-a^2)}{\sqrt{k}} - a u \right)^2 + \bar N + \bar h_{\rm int} + \frac{\bar u^2}{4}.
    \end{split}
\end{equation}
The corresponding level matching condition reads $\mathfrak{w} \mathfrak{p}  + N + h_{\rm int} = \bar N + \bar h_{\rm int}$. This spectrum smoothly reduces to the uncharged Lorentzian spectrum \eqref{eq:uncharged_spectrum_lorentzian} in the limit $a \to 0$ and formally coincides with the charged Euclidean spectrum \eqref{eq:charged_ws_spectrum} upon setting $w=0$ and analytically continuing $\ell = i E$. 

Imposing the on-shell condition yields the target-space energy spectrum:
\begin{equation}\label{eq:charged_energy}
    E=\frac{2\sqrt{k}}{1-a^2} \left( \frac{au}{2} \pm \sqrt{-\frac{j(j-1)}{k-2}+  N + h_{\rm int} +\frac{u^2}{4} -1} \, \right).
\end{equation}
Although the energy spectrum appears to diverge in the extremal limit $a \to 1$, the extremal regime in target space cannot be obtained as a smooth limit of the non-extremal solution. As discussed in the following section, analyzing the extremal black hole requires starting directly from the extremal coset construction. Furthermore, the energy $E$ defined in \eqref{eq:charged_energy} is conjugate to the time coordinate $t$ in \eqref{eq:3dmetric}. The physical energy $E'$ measured by an asymptotic observer is obtained by stripping away the redshift factor $\frac{\sqrt{k}}{1-a^2}$, making it conjugate to the proper time coordinate $\tau=\frac{\sqrt{k}t}{1-a^2}$. 

The analysis regarding scattering states and horizon-trapped states (and the corresponding signature of the black hole/string transition) follows verbatim from the discussion of the uncharged case presented in Section \ref{sec:uncharged_lorentzian} under the replacements $\mathcal M^2 \to \mathcal M^2 +u^2$ and $E' \to E' - a u$. This yields the same critical threshold $k=3$, demonstrating once again its independence from the charge. Similarly, using the local inverse temperature
\begin{equation}
    \beta_{\text{\tiny BH}} (\rho) =2 \pi \sqrt{k} \, \frac{\tanh \left( \frac{\rho}{\sqrt{k}}\right)}{1-a^2 \tanh^2\left( \frac{\rho}{\sqrt{k}}\right)},
\end{equation}
we find that the discussion of the stretched horizon region parallels that of the uncharged case: comparing $\beta_{\text{\tiny BH}} (\rho)$ with the inverse Hagedorn temperature $\beta_{\text{\tiny H}} (a)$ in \eqref{eq:charged_hagedorn} shows that the spatial extent of the stretched horizon diverges as $k \to 3$.

\section{Extremal coset}\label{sec:extremality}

So far, we have considered the black hole associated with the $\frac{\SLR \times U(1)_x}{U(1)}$ coset away from extremality. While the extremal limit of worldsheet quantities is smooth and well-defined, a subtlety arises in target space, where the limit becomes singular. This behavior can be traced back to the change of coordinates \eqref{eq:change_coord} and is manifest in the target-space energy spectrum \eqref{eq:charged_energy}. Physically, it reflects a well-known feature of the extremal 2D black hole: as extremality is approached, the near-horizon geometry develops an AdS$_2$ throat supported by a gauge field and a constant dilaton \cite{Strominger:1998, Lowe:1994, Giveon:2006}. Consequently, the coset at $a=1$ captures only this throat; the asymptotic region, and with it the notion of energy measured at infinity, decouples from the description.

\subsection{Worldsheet spectrum}\label{sec:extremality_gen}

From the semiclassical analysis, the extremal limit $a \to 1$ of the boosted black string \eqref{eq:3dmetric} reads
\begin{equation}\label{eq:extremal_geometry}
    \begin{split}
        ds_{(3)}^2 & = - k \sinh^2(\rho) d t^2 + k d \rho^2 +  d x^2 + 2\sqrt{k} \sinh^2(\rho) dx dt  , \\
        B &=\sqrt{k} \, \sinh^2(\rho) \ d x\wedge  d t, \qquad \Phi=\Phi_0.
    \end{split}
\end{equation}
This semiclassical geometry is locally equivalent to $\ads$, written as a fibration over AdS$_2$ with $x'=2x/\sqrt{k}$ parametrizing the fiber coordinate. As explicitly discussed in the next section, it corresponds to the self-dual orbifold of $\ads$, which describes the near-horizon geometry of the extremal BTZ black hole. Upon dimensional reduction we obtain
\begin{equation}\label{eq:ext_geom}
    \begin{split}
        ds_{(2)}^2&=\frac{k}{4} \left( -\sinh^2(\sigma)dt^2 + d\sigma^2\right), \\
        A_1 = A_2 &= \sqrt{k} \sinh^2 \left( \frac{\sigma}{2} \right) dt, \qquad \Phi=\Phi_0,
    \end{split}
\end{equation}
where $\sigma = 2 \rho$. This corresponds to AdS$_2$ with a gauge field and a constant dilaton, written in Rindler-type coordinates. The corresponding thermodynamic quantities are 
\begin{equation}\label{eq:extremal_quantities}
    Q_{\text{\tiny BH}}=  \frac{2 \, e^{-2 \Phi_0}}{\sqrt{k}}, \qquad T=0, \qquad \mu=1, \qquad S_{\text{\tiny BH}} = \pi \sqrt{k} Q_{\text{\tiny BH}}  = 2 \pi e^{-2 \Phi_0}.
\end{equation}
Here $T=0$ is the temperature of the asymptotic frame of the non-extremal family. With respect to the throat time $t$, the Rindler horizon at $\sigma=0$ has a finite temperature $1/2\pi$.

From the worldsheet point of view, the extremal black hole is obtained by performing a purely asymmetric gauging of the $\SLR$ part, acting on $\SLR$ to the right only. In particular, for the Euclidean extremal background the $U(1)$ gauge group acts as 
\begin{equation}
    \left( g, \, x_{\text{\tiny L}}, \, x_{\text{\tiny R}} \right) \longrightarrow \left( g \, e^{2  \epsilon_{\text{\tiny R}} \eta  T^3}, \, x_{\text{\tiny L}} - i \epsilon \eta, \, x_{\text{\tiny R}}  \right),
\end{equation}
which corresponds to \eqref{eq:gauging_euclidean} with $\epsilon_{\text{\tiny L}}=0$. Following the usual procedure yields the analytic continuation of \eqref{eq:extremal_geometry}, i.e. Euclidean AdS$_2$ with an imaginary gauge field, upon identifying $\epsilon_{\text{\tiny R}}=1$ and $\epsilon = \sqrt{k}$. One can therefore perform exact worldsheet calculations directly at extremality rather than managing limiting procedures. 

Since the left-moving sector of $\SLR$ is not gauged, the quantum number $m$ is unconstrained, and only the right-moving one is fixed by the gauge condition
\begin{equation}
    \bar m + \frac{kw}{2} - \frac{i\sqrt{k}u}{2}=0,
\end{equation}
from which 
\begin{equation}\label{eq:ext_spectrum_eucl}
\begin{split}
    h&=-\frac{j(j-1)}{k-2} -m w -\frac{kw^2}{4} +N + h_{\rm int}, \\
    \bar h &= -\frac{j(j-1)}{k-2}+ \frac{kw^2}{4}+\bar N + \bar h_{\rm int} -\mathfrak{w} \mathfrak{p}  -\frac{iw\sqrt{k}u}{2},
    \end{split}
\end{equation}
which is the limit $a \to 1$ of \eqref{eq:charged_ws_spectrum} if rewritten in terms of the angular momentum $\ell=m-\bar m$ and $u^2 - \bar u^2=4\mathfrak{w} \mathfrak{p} $.

In Euclidean AdS$_2$, the time circle still shrinks smoothly at the origin, but its size grows without bound towards the boundary. Hence there is no asymptotic thermal circle of finite size, and therefore no Hagedorn temperature and asymptotic winding mass. However, since the time circle is contractible, winding states can still condense, as in the cigar. In particular, the uncharged winding states $w=\pm1$, $\ell=\mathfrak{w}= \mathfrak{p} =N=h_{\rm int}=0$ have the same worldsheet conformal dimension as in the non-extremal case and lie inside the window $\frac{1}{2}<j<\frac{k-1}{2}$ for $k>3$. 

Analogously, the Lorentzian extremal coset is obtained starting from the gauging \eqref{eq:gauging_lorentzian} with $\epsilon_{\text{\tiny L}}=0$, $\epsilon_{\text{\tiny R}}=1$ and $\epsilon = - \sqrt{k}$.
The gauge condition implies $ \bar \lambda =\sqrt{k} \,\frac{u}{2}$ so that the spectrum is  
\begin{equation}\label{eq:extremal_lorentzian_spectrum}
    \begin{split}
    h = - \frac{j(j-1)}{k-2}+ N + h_{\text{int}}  , \qquad 
    \bar h =  -\frac{j (j-1)}{k-2} + \bar N + \bar h_{\text{int}} +\frac{\bar u^2 - u^2}{4} , 
    \end{split}
\end{equation}
which is exactly the result \eqref{eq:charged_lorentzian_spectrum} in the limit $a \to 1$. Note that the hyperbolic eigenvalue $\lambda$ is left free, and it is the energy conjugate to the Rindler time of the throat. Since $\SLR_{\text{\tiny L}}$ is unbroken, the same representation can also be decomposed in the elliptic basis, and the label $j$ does not depend on which basis is chosen.  

By imposing the on-shell condition in the left sector and defining the mass of the corresponding state by
\begin{equation}
\mathcal M^2 -  u^2 = 4(N + h_{\rm int}-1),
\end{equation}
a state in $\mathcal{D}^+_j$ is a primary of the boundary CFT$_1$ with scaling dimension
\begin{equation}
j=\frac12\left(1+\sqrt{1+(k-2) \left( \mathcal M^2 - u^2 \right)} \, \right),
\end{equation}
with descendants $j+q$, $q \in \mathbb N$. In particular, the states are:
\begin{itemize}
\item $N=h_{\rm int}=0$: this is the bosonic tachyon, corresponding to $j$ being complex;
\item $N+h_{\rm int}=1 \Longrightarrow \mathcal M^2 = u^2$: these states saturate a sort of stringy extremality bound; by level matching, their right-movers are excited at level $\bar N + \bar h_{\rm int}-1=\mathfrak{w} \mathfrak{p} $. These extremal string states have $j=1$ and are normalizable if $k>3$;
\item $N+h_{\rm int}\ge 2 \Longrightarrow \mathcal M^2 >  u^2$: these are massive states with $j>1$, and lie within the window $\frac{1}{2}<j<\frac{k-1}{2}$ as long as $N+h_{\rm int}-1<\frac{(k-1)(k-3)}{4(k-2)}$. 
\end{itemize}
This analysis shows that the $k=3$ threshold remains visible within the AdS$_2$ throat. The previous diagnostics involved the asymptotic winding mode and the boundary thermodynamics, which depend on the linear-dilaton region that disappears at $a=1$. In the extremal CFT, the same information is carried by the states saturating the stringy extremality bound $\mathcal M = |u|$; they lie at $j=1$ and are normalizable if $k>3$. This is not an independent criterion; $j=1$ is the spin of the $SL(2, \mathbb C)$-invariant vacuum of $\ads$, whose normalizability controls the transition at $k=3$ in three dimensions \cite{Giveon_transition:2005}. Under spectral flow $\mathcal{D}^{+,0}_1 \simeq \mathcal{D}^{-,1}_{k/2-1}$, they map directly to the winding-condensate states of the seed geometry discussed below \eqref{eq:ext_spectrum_eucl}. The extremal theory therefore tracks the $k=3$ transition point, matching the critical threshold of the non-extremal family and $\ads$.

The extremal coset thus provides an exact worldsheet description of the AdS$_2$ throat, with the same $k=3$ transition as the non-extremal family and $\ads$. What it does not yet provide is an account of the extremal entropy \eqref{eq:extremal_quantities}. In the following, we address this by means of the self-dual orbifold of $\ads$.

\subsection{Self-dual orbifold and extremal entropy}\label{sec:entropy}

The extremal coset $\frac{SL(2,\mathbb R)\times U(1)_x}{U(1)}$ is equivalent to the self-dual orbifold of $\ads$ \cite{Coussaert:1994}, which describes the near-horizon geometry of extremal BTZ black hole \cite{Balasubramanian:2003, Balasubramanian:2009, Martinec:2023}. The near-horizon region of the extremal BTZ and the extremal 2D black hole are therefore two descriptions of the same worldsheet CFT \cite{Giveon:2005}, and consequently share the same classical entropy. According to the heuristic argument in \cite{Giveon:2006}, this entropy can be computed by considering the excited sector of the CFT dual to the self-dual orbifold. Below, we make this correspondence precise: we derive the orbifold spectrum, identify the central charge and the excitation level of the chiral sector with the background charges $Q_w$ and $Q_p$, and recover the extremal entropy \eqref{eq:extremal_quantities} via Cardy's formula.

The gauged action for the extremal Lorentzian coset can be derived from the non-extremal one \eqref{eq:charged_action} by setting $\epsilon_{\text{\tiny R}}=1$, $\epsilon_{\text{\tiny L}} = 0$, and $\epsilon = -\sqrt{k}$. Explicitly, the action reads
\begin{equation}
    \begin{split}
        S = \frac{k}{\pi} \int d^2 \sigma \, \Bigg( & - \sinh^2(\rho) \, \partial t \, \bar{\partial} t  + \partial \rho \, \bar{\partial} \rho + \cosh^2(\rho) \, \partial \theta \, \bar{\partial} \theta + \sinh^2(\rho) \left(\partial \theta \bar \partial t - \partial t \bar \partial \theta \right) \\
        &+ 2 \mathcal A \, \bar{\mathcal A} - 2  \left( \cosh^2(\rho) \, \bar{\partial} \theta + \sinh^2(\rho) \, \bar{\partial} t \right) \mathcal A + \frac{1}{k} \partial x\left( \bar \partial x + 2 \sqrt{k} \bar{\mathcal A}\right)\Bigg),
    \end{split}
\end{equation}
and is invariant under 
\begin{equation}
\begin{split}
    \theta \to \theta +  \eta , \qquad  t \to t - \eta , \qquad x \to x - \sqrt{k} \eta, \qquad \mathcal A \to \mathcal A + \partial \eta, \qquad \bar{\mathcal A} \to \bar{\mathcal A} + \bar{\partial} \eta.
    \end{split}
\end{equation}
Imposing the gauge-fixing condition $x=0$ reduces the coset to be locally equivalent to the $\SLR$ WZW model. This can be seen before imposing a gauge by introducing the gauge-invariant variables
\begin{equation}\label{eq:extremal_variables}
    \hat{g} = g \, e^{\frac{2 x T^1}{\sqrt{k}}} \Longleftrightarrow \hat \theta = \theta + \frac{x}{\sqrt{k}}, \quad \hat t = t - \frac{x}{\sqrt{k}}, \qquad \hat{\mathcal A}=\mathcal A-\frac{\partial x}{\sqrt{k}}, \quad \hat{\bar{\mathcal A}} = \bar{\mathcal A} - \frac{\bar{\partial}x}{\sqrt{k}},
\end{equation}
in terms of which the action becomes (up to a total derivative)
\begin{equation}\label{eq:action_extremal}
    \begin{split}
        S = \frac{k}{\pi} \int d^2 \sigma \, \Bigg( & - \sinh^2(\rho) \, \partial \hat t \, \bar{\partial} \hat t  + \partial \rho \, \bar{\partial} \rho + \cosh^2(\rho) \, \partial \hat \theta \, \bar{\partial} \hat \theta + \sinh^2(\rho) \left(\partial \hat \theta \bar \partial \hat t - \partial \hat t \bar \partial \hat \theta \right) \\
        &+ 2 \hat{\mathcal A} \, \hat{\bar{\mathcal A}} - 2  \left( \cosh^2(\rho) \, \bar{\partial} \hat \theta + \sinh^2(\rho) \, \bar{\partial} \hat t \right) \hat{\mathcal A} \Bigg).
    \end{split}
\end{equation}
Note that $\hat{g}$ and $g$ are related via $x'=2x/\sqrt{k}$, where $x'$ parametrizes the circle fibration over AdS$_2$ already identified in the semiclassical geometry \eqref{eq:ext_geom}. Integrating out the Lagrange multiplier $\hat{\mathcal A}$ leaves the $\SLR$ WZW model for $\hat g$ in the hyperbolic parametrization.

However, imposing the gauge choice $x=0$ does not fix the gauge completely: since $x \sim x+2 \pi R_x$ is compact, residual gauge transformations of the form $\sqrt k \eta = 2 \pi R_x \mathfrak{w} $ ($\mathfrak{w} \in \mathbb Z$) leave the gauge condition invariant. On the group element $\hat g \in \SLR$, these transformations correspond to discrete identifications generated by the hyperbolic element
\begin{equation}\label{eq:extremal_id}
    \hat g \sim \hat g \gamma^{\mathfrak{w}}, \qquad \gamma = e^{2 \pi r_0 T^1}, \qquad r_0 = \frac{2 R_x}{\sqrt{k}}.
\end{equation}
In terms of the light-cone coordinates $\vartheta = \hat \theta + \hat t$ and $\varphi= \hat \theta - \hat t$, this identification leaves $\vartheta$ and $\rho$ invariant, while shifting $\varphi \to \varphi + 2 \pi r_0 \mathfrak{w}$. In particular, configurations where $x$ winds $\mathfrak{w}$ times correspond to twisted boundary conditions for $\hat g \in \SLR$, defining the twisted sectors of the orbifold. Overall, the extremal coset is equivalent to the self-dual $\frac{\SLR}{\Gamma}$ orbifold (with $\Gamma=\langle \gamma \rangle \simeq \mathbb Z$), which describes the near-horizon region of the extremal BTZ black hole. Geometrically, the self-dual orbifold is a circle fibration over AdS$_2$; the isometry group is $\SLR_{\text{\tiny L}} \times U(1)_{\text{\tiny R}}$, with $\SLR_{\text{\tiny L}}$ acting on the base AdS$_2$.

The corresponding worldsheet spectrum can be obtained by following the construction of the BTZ spectrum in Section \ref{sec:sl2}. Since $\Gamma$ acts only on the right, the $\SLR_{\text{\tiny L}}$ symmetry is unbroken, whereas the $\SLR_{\text{\tiny R}}$ sector is broken down to the hyperbolic subgroup $U(1)_{\text{\tiny R}}$ generated by the right-moving current $\bar J^1_0$. As in the BTZ case, the spectrum is built from two ingredients: the twisted sectors and the projection onto $\Gamma$-invariant states. Denoting by $\bar \lambda$ the eigenvalue of $U(1)_{\text{\tiny R}}$, the identification \eqref{eq:extremal_id} acts on states of the untwisted sector as a right-translation $e^{2 \pi i r_0 \bar \lambda}$, imposing the quantization condition $r_0 \bar \lambda \in \mathbb Z$. In contrast, the twist $\gamma^{\mathfrak{w}}$ acts as spectral flow on $U(1)_{\text{\tiny R}}$ only, shifting the right-charge by
\begin{equation}
    \bar \lambda' = \bar \lambda - \frac{k}{2} \mathfrak{w} r_0.
\end{equation}
Unlike the BTZ case, there is no compensating shift in the left-moving charge because $\SLR_{\text{\tiny L}}$ is left unbroken. Consequently, it is not clear a priori which combination of $\bar \lambda$ and $\bar \lambda'$ is quantized by the identification \eqref{eq:extremal_id} within the twisted sector.

This issue is settled by recognizing that the twist acts as a spatial translation on the group element. The corresponding canonical momentum can be computed from the action \eqref{eq:action_extremal} after integrating out the Lagrange multiplier. The relevant terms evaluate to
\begin{equation}
    P_{\rm can} =  \oint \frac{d \sigma}{2\pi} \left( k\left( \cosh^2(\rho) \, \bar{\partial} \hat \theta + \sinh^2(\rho) \, \bar{\partial} \hat t \right) + \frac{k}{4} \partial_\sigma (\hat \theta - \hat t) + \frac{k}{4} \partial_\sigma (\hat \theta + \hat t)\right),
\end{equation}
where the first term coincides with the zero-mode of the right-moving gauge current $\bar J^1_0$, while the last term integrates to zero as $\vartheta = \hat \theta + \hat t$ is periodic in any sector. By using $\varphi = \hat \theta - \hat t$ and decomposing it as $\varphi = \tilde \varphi - \mathfrak{w} r_0  (\tau-\sigma)$ in terms of its single-valued periodic part $\tilde \varphi$, the canonical momentum in an arbitrary twisted sector reduces to
\begin{equation}
    P_{\rm can} = \left(\bar \lambda - \frac{k}{2}\mathfrak{w} r_0 \right) + \frac{k}{4}\mathfrak{w} r_0 = \bar \lambda - \frac{k}{4}\mathfrak{w} r_0 =\frac{\bar \lambda + \bar \lambda'}{2}.
\end{equation}
Note that the canonical momentum is just the average between the unflowed and the flowed charges $\bar \lambda$ and $\bar \lambda'$, exactly as the momentum $\frac{1}{2}(p_{\text{\tiny L}} + p_{\text{\tiny R}})$ of a compact boson in a winding sector. Consequently, the quantization condition in the twisted sectors takes the form
\begin{equation}
\mathfrak{p} \equiv r_0 P_{\rm can}=r_0 \bar \lambda - \frac{k}{4} \mathfrak{w} r_0^2 \in \mathbb Z,
\end{equation}
where $\mathfrak{p}$ is identified as the momentum along the compact coordinate $x$. Indeed, according to \eqref{eq:extremal_variables}, a translation along $x$ corresponds to a translation along $\varphi$ implemented by $\gamma$.

Overall, plugging these relations into \eqref{eq:btz_h} yields the spectrum of the self-dual $\frac{\SLR}{\Gamma}$ orbifold 
\begin{equation}
    h = - \frac{j(j-1)}{k-2} + N + h_{\rm int}, \qquad \bar h =  - \frac{j(j-1)}{k-2} - \mathfrak{w} \mathfrak{p} + \bar N + \bar h_{\rm int},
\end{equation}
which exactly reproduces the Lorentzian spectrum of the extremal $\frac{\SLR \times U(1)_x}{U(1)}$ coset \eqref{eq:extremal_lorentzian_spectrum}.

Exploiting this equivalence, one constructs the spacetime Virasoro algebras $\mathcal{L}_n$ and $\bar{\mathcal{L}}_n$ of the dual CFT with central charge $c_{\rm st}$ from the worldsheet currents $J^a_n$ and $\bar J^a_n$ \cite{Giveon:1998, Kutasov:1999}. Their global parts coincide with the zero modes of the worldsheet currents: in particular, $J_0^a$ of $\SLR_{\text{\tiny L}}$ generate $\mathcal{L}_{0, \pm 1}$, which act as the isometry group of AdS$_2$.

The authors of \cite{Balasubramanian:2009} showed that the near-horizon limit of the extremal BTZ acts on the boundary as an infinite boost with a compact null direction, realizing the discrete light-cone quantization (DLCQ) of the dual CFT \cite{Strominger:1998}. As a consequence, one sector is frozen in its ground state and the other is excited. For the self-dual orbifold, the frozen sector is the left-moving one. The generators of the excited (right-moving) Virasoro algebra survive with the original parent central charge, with the excitation level given by the momentum carried by the background along the compact null direction, i.e. by the background charge $Q_p$ in \eqref{eq:back_charges}:
\begin{equation}
    \mathcal{L}_0 -\frac{c_{\rm st}}{24} = 0, \qquad  \bar{\mathcal{L}}_0 - \frac{c_{\rm st}}{24} = Q_p.
\end{equation}
The AdS$_2$ isometry group $\SLR_{\text{\tiny L}}$ resides in the frozen sector and acts trivially on physical states, as non-zero eigenvalues would correspond to non-extremal excitations. Crucially, the extremal entropy is accounted for by the degeneracy of the excited sector.

To proceed further, recall that the spacetime central charge for any $\ads$ orbifold is $c_{\rm st}=6kp$, where $p$ is the number of fundamental strings producing the throat, i.e. the units of NS-NS $H$-flux \cite{Giveon:1998, Seiberg:1999}. In the background geometry, these $p$ strings wrap the spatial circle of the BTZ angular direction. In the near-horizon limit of the extremal BTZ black hole, this spatial circle becomes the fiber of the self-dual orbifold, i.e. the $x$-circle of the coset. Consequently, the number of strings wrapping the fiber coincides with the winding charge of the background, i.e. $p \equiv Q_w$. Since $Q_w \propto e^{-2 \Phi_0}$, this identification is consistent with $c_{\rm st} \sim1/g_s^2$ \cite{Giveon:2006, Giveon:1998}.

With the chiral central charge and excitation level established, we can compute the microscopic degeneracy of states using Cardy's formula. The latter requires a normalizable $\SLC$-invariant vacuum. This is the state $j=1$, which lies in the window $\frac{1}{2}<j<\frac{k-1}{2}$ if $k>3$. Modular invariance guarantees the formula to hold only for $\bar{\mathcal L}_0 \gg \frac{c_{\rm st}}{24}$, i.e. $R_x \gg \sqrt{k/4}$: by T-duality, we can extend the regime of validity to include also $R_x \ll \sqrt{4/k}$. In this regime, Cardy's formula gives the extremal black hole entropy
\begin{equation}
    S_{\text{\tiny BH}} = 2 \pi \sqrt{\frac{c_{\rm st}}{6} \left( \bar{\mathcal{L}}_0 - \frac{c_{\rm st}}{24} \right)} = 2\pi \sqrt{k Q_p Q_w},
\end{equation}
which is exactly the classical extremal black hole entropy \eqref{eq:extremal_quantities} upon using $Q_{\text{\tiny BH}}=2\sqrt{Q_wQ_p}$. The microstates are not constructed explicitly: the agreement shows that the classical entropy, including its coefficient, is the one dictated by the symmetry algebra of the dual CFT at the given background charges.

\subsection{Near-extremal corrections}\label{sec:schwarzian}

While Cardy's formula reproduces the classical entropy at extremality, it provides no insight into the near-extremal regime. However, it is well-known that the thermodynamic behavior of black holes with an AdS$_2$ throat is governed by a universal set of nearly gapless modes, whose dynamic is described by the Schwarzian theory \cite{Stanford:2017, Mertens:2023}. At fixed black hole charge, these modes modify the partition function as \cite{Iliesiu:2021, Heydeman:2022, Iliesiu:2022}
\begin{equation}\label{eq:schw_goal}
\ln Z=S^{\rm ext}_{\text{\tiny BH}} +2\pi^2 C\,T+\frac{3}{2}\ln T+\dots,
\end{equation}
where $S^{\rm ext}_{\text{\tiny BH}}$ is the extremal black hole entropy and $C$ is the heat capacity. The first two terms are classical, while the temperature-dependent logarithmic term is a one-loop effect, which becomes important at temperatures $T \lesssim 1/C$. 

The analysis of \cite{Toni:2026} establishes semiclassically that the 2D charged black hole develops an AdS$_2$ throat and, by adapting the method of \cite{Iliesiu:2021}, recovers the universal behavior \eqref{eq:schw_goal}. This heuristic result was subsequently confirmed from a string-theoretic computation in \cite{Li:2026}, where the logarithmic correction was extracted directly from the worldsheet torus partition function. In the following, we show that deforming the self-dual orbifold slightly away from extremality reproduces this same one-loop correction.

According to the analysis of the self-dual orbifold in the previous section, the left-moving sector of the dual CFT is frozen in its ground state $\mathcal L_0=\frac{c_{\rm st}}{24}$, whereas the energy of the right-moving sector is fixed at $\bar{\mathcal L}_0 - \frac{c_{\rm st}}{24} = Q_p$. Since the Kaluza--Klein charge $Q_p$ of the 2D black hole corresponds to the momentum along the angular circle of the BTZ black hole, the spin of the dual CFT $J=\bar{\mathcal L}_0 - \mathcal L_0$ then reduces to $J=Q_p$.

In general, we can parametrize a small deformation of the self-dual orbifold as $\hat g\sim e^{2\pi r_{\text{\tiny L}}T^1}\,\hat g\,e^{2\pi r_{\text{\tiny R}}T^1}$, with $r_{\text{\tiny L}}\ll r_{\text{\tiny R}}$ ($r_{\text{\tiny R}} \equiv r_0$ in the previous section). This geometry describes the near-extremal rotating BTZ black hole at left- and right-moving temperatures $T_{\text{\tiny L,R}}=r_{\text{\tiny L,R}}/2\pi$, featuring a cold left-moving sector $T_{\text{\tiny L}} \ll T_{\text{\tiny R}}$. Its canonical partition function is
\begin{equation}\label{eq:schw_Z}
Z(\beta_{\text{\tiny L}},\beta_{\text{\tiny R}})=\text{Tr} \left( e^{-\beta_{\text{\tiny L}}\left(\mathcal L_0-\frac{c_{\rm st}}{24}\right)}\,e^{-\beta_{\text{\tiny R}}\left(\bar{\mathcal L}_0-\frac{c_{\rm st}}{24}\right)} \right).
\end{equation}
Since the overall inverse temperature is $\beta=\frac12(\beta_{\text{\tiny L}}+\beta_{\text{\tiny R}})$, the near-extremal limit $r_{\text{\tiny L}} \to 0$ yields $T\simeq 2T_{\text{\tiny L}}$; consequently, the functional dependence of the partition function on $T$ and on $T_{\text{\tiny L}}$ differs only by a constant. Furthermore, fixing the black hole charge $Q_{\text{\tiny BH}} = 2 \sqrt{Q_w Q_p}$ is equivalent to fixing the spin of the dual CFT. Thus, when the left-movers are excited by an energy $E_{\text{\tiny L}} \sim T_{\text{\tiny L}}$, the right-moving level becomes $Q_p+E_{\text{\tiny L}}$. Near extremality, $E_{\text{\tiny L}}$ vanishes as $T_{\text{\tiny L}}\to0$ and becomes negligible compared to $Q_p$, modifying the entropy of the right sector only by terms that vanish as $T_{\text{\tiny L}}\to0$. Treating the right-movers microcanonically is therefore exact up to corrections that vanish in the extremal limit.

The standard way to evaluate \eqref{eq:schw_Z} is to invoke modular invariance \cite{Ghosh:2020}, which exchanges the two cycles of the boundary torus:
\begin{equation}\label{eq:schw_modular}
Z(\beta_{\text{\tiny L}},\beta_{\text{\tiny R}})=Z\!\left(\frac{4\pi^2}{\beta_{\text{\tiny L}}},\frac{4\pi^2}{\beta_{\text{\tiny R}}}\right).
\end{equation}
Because the right-moving inverse temperature $4\pi^2/\beta_{\text{\tiny R}}$ in the dual channel is large, only the vacuum module survives, provided the theory has a twist gap. For the bosonic string on AdS$_3$ this is the case for $k>3$ \cite{Ferko:2025}. Therefore
\begin{equation}\label{eq:schw_dom}
Z(\beta_{\text{\tiny L}},\beta_{\text{\tiny R}})\simeq \chi_0\!\left(\frac{4\pi^2}{\beta_{\text{\tiny L}}}\right)\bar\chi_0\!\left(\frac{4\pi^2}{\beta_{\text{\tiny R}}}\right),
\end{equation}
where $\chi_0$ is the character of the vacuum module. Notably, the existence of this vacuum module relies on a normalizable $SL(2,\mathbb C)$-invariant vacuum: this is the state with $j=1$, which belongs to the window $\frac12<j<\frac{k-1}{2}$ only for $k>3$. 

As the right-moving sector is treated microcanonically, its contribution to the entropy is simply the Cardy count discussed in the previous section. On the other hand, the vacuum character of the left-moving sector is evaluated at the small argument $x\equiv 4\pi^2/\beta_{\text{\tiny L}}=4\pi^2T_{\text{\tiny L}}$:
\begin{equation}\label{eq:schw_chi0}
\chi_0(x)=e^{\frac{c_{\rm st}x}{24}}\prod_{n\geq 2}\frac{1}{1-e^{-nx}}=e^{\frac{(c_{\rm st}-1)x}{24}}\;\frac{1-e^{-x}}{\eta\!\left(\frac{ix}{2\pi}\right)}.
\end{equation}
For $x\to 0$, all the factors in the product approach zero and none of them can be neglected, reflecting that all boundary gravitons are nearly gapless. To evaluate \eqref{eq:schw_chi0} in this limit, we apply the modular property of the Dedekind function $\eta(-1/\tau)=\sqrt{-i\tau}\,\eta(\tau)$, which gives
\begin{equation}
\eta\!\left(\frac{ix}{2\pi}\right)=\sqrt{\frac{2\pi}{x}}\;\eta\!\left(\frac{2\pi i}{x}\right)=\sqrt{\frac{2\pi}{x}}\;e^{-\frac{\pi^2}{6x}}\left(1+O\big(e^{-4\pi^2/x}\big)\right).
\end{equation}
Together with $1-e^{-x}\simeq x$, the vacuum character becomes
\begin{equation}\label{eq:schw_chi0_asym}
\chi_0(x)\simeq \frac{x^{3/2}}{\sqrt{2\pi}}\;e^{\frac{\pi^2}{6x}}\;e^{\frac{(c_{\rm st}-1)x}{24}} .
\end{equation}
Substituting $x=4\pi^2/\beta_{\text{\tiny L}}$, the partition function reads
\begin{equation}\label{eq:schw_ZL}
Z\simeq  (2\pi)^{5/2}\;T_{\text{\tiny L}}^{3/2} \exp\left(S^{\rm ext}_{\text{\tiny BH}} + \frac{\pi^2(c_{\rm st}-1)}{6}\,T_{\text{\tiny L}} + \frac{1}{24 T_{\text{\tiny L}}}\right).
\end{equation}
Finally, using the thermodynamic relation $S=(1-\beta\partial_\beta)\ln Z$, we obtain
\begin{equation}\label{eq:schw_S}
S=S^{\rm ext}_{\text{\tiny BH}}+\frac{\pi^2(c_{\rm st}-1)}{6}\,T+\frac{3}{2}\ln T+\dots,
\end{equation}
which reproduces \eqref{eq:schw_goal} upon identifying the coefficient of the linear-temperature term with the heat capacity of the black hole.

While this derivation deforms the self-dual orbifold into a near-extremal rotating BTZ black hole, the near-extremal black string and the corresponding near-extremal charged 2D black hole represent a different deformation of the same extremal geometry. The result nevertheless applies to the 2D black hole: both deformations break the throat isometry $\SLR_{\text{\tiny L}}$ down to $U(1)_{\text{\tiny L}}$ through the same generator $T^1$, with a parameter proportional to the temperature ($r_{\text{\tiny L}} \propto T_{\text{\tiny L}}$ and $\epsilon_{\text{\tiny L}} \propto T_{\text{\tiny BH}}$, respectively). Within the throat, both geometries reduce to AdS$_2$ with a constant dilaton, so that their low-energy dynamics are governed by the same Schwarzian theory; the two families differ only in the value of the heat capacity $C$.

\section{Conclusion}\label{sec:conclusion}

In this paper, we have presented a unified worldsheet CFT analysis of the black hole/string transition for both uncharged $\frac{\SLR}{U(1)}$ and charged $\frac{\SLR \times U(1)_x}{U(1)}$ 2D black holes. By performing canonical quantization across Euclidean and Lorentzian signatures, we established that the critical transition threshold $k=3$ is strictly charge-independent. In Lorentzian signature, we showed that the window $1<j<\frac{k-1}{2}$ of discrete states, which we interpret as horizon-trapped, closes at  $k=3$. In Euclidean signature, we argue that the asymptotic winding mass being charge independent is a consequence of the structure of the charged black hole itself. In particular, in Appendix \ref{sec:alpha_corrections} we explicitly compute the fully $1/k$-corrected charged geometry starting from the uncharged one, showing that the asymptotic dilaton slope of the charged case differs from that of the uncharged case only by a constant.

Moreover, we observe that the $k=3$ threshold remains visible within the AdS$_2$ throat of the extremal coset: the string states saturating the stringy extremality bound reside at spin $j=1$, and their normalizability condition is the vacuum-normalizability condition of $\ads$, which maps under spectral flow onto the winding condensate normalizability of the uncharged seed. Finally, by mapping the extremal coset to the self-dual orbifold of $\ads$, we reproduce the classical extremal black hole entropy, including its coefficient, via Cardy's formula applied to the chiral sector of the dual CFT. Extending this map slightly away from extremality and exploiting modular invariance of the dual partition function, we further recover the universal one-loop temperature-dependent logarithmic correction to the near-extremal black hole entropy. Crucially, the existence of the Schwarzian sector requires both the normalizability of the $j=1$ $\SLC$-invariant vacuum and a twist gap in the dual CFT. As these conditions hold precisely for $k>3$, the transition threshold $k=3$ also marks the breakdown of the universal quantum-corrected near-extremal black hole regime.

\section{Acknowledgement}
I would like to thank Mukund Rangamani and Ziyi Li for the many insightful discussions and for providing useful feedback on the draft.
\newpage

\appendix

\section{Free boson conventions}\label{sec:free_boson}

In the following, we collect useful conventions and properties regarding the free boson used throughout this paper \cite{Polchinski:2007}. We begin with the action of a free boson 
\begin{equation}
    S =  \frac{e^{i \pi \delta}}{\pi} \int d^2 \sigma \, \partial x \, \bar{\partial} x,
\end{equation}
where $\delta \in \lbrace 0,1 \rbrace$ distinguishes between a spacelike and timelike boson, respectively. In particular, we set $d^2 \sigma = d \sigma d \tau$ with $\partial = \frac{1}{2}(\partial_\tau -i \partial_\sigma)$ and $\bar \partial = \frac{1}{2}(\partial_\tau +i \partial_\sigma)$ in Euclidean signature, whereas $\partial_{\pm} = \frac{1}{2}(\partial_\tau \pm \partial_\sigma)$ in Lorentzian signature.

From the two-point correlation function
\begin{equation}
    \langle{x(z,\bar z) x(w, \bar{w})}\rangle = - \frac{e^{i \pi \delta}}{2} \ln |z-w|^2,
\end{equation}
we derive the usual OPE relation
\begin{equation}
    \partial x(z) \, \partial x(w) \sim - \frac{e^{i \pi \delta}}{2(z-w)^2}.
\end{equation}
By defining the conserved currents as
\begin{equation}
    J = i \, \partial x, \qquad \bar J =  i \, \bar \partial x,
\end{equation}
their OPEs read
\begin{equation}
    J(z) J(w) \sim \frac{e^{i \pi \delta}}{2(z-w)^2}, \qquad \bar J (\bar z) \bar J (\bar w) \sim \frac{e^{i \pi \delta}}{2( \bar z- \bar w)^2}.
\end{equation}
The usual mode expansion of the above currents yields the $\mathfrak{u}(1)$ current algebra
\begin{equation}
    \left[ J_n, J_m \right] = e^{i \pi \delta} \frac{n}{2} \, \delta_{n+m,0}.
\end{equation}
Via the Sugawara construction, the stress-energy modes are
\begin{equation}
    \begin{split}
        L_0 = e^{i \pi \delta} \left(2 \sum_{m = 1}^\infty J_{-m} J_m + J_0^2 \right), \qquad L_{n \neq 0} = e^{i \pi \delta} \sum_{m \in \mathbb{Z}} J_{n-m} J_m,
    \end{split}
\end{equation}
and satisfy the Virasoro algebra with central charge $c_{\mathfrak{u}(1)}=1$
\begin{equation}
    \left[ L_n, L_m\right] = (n-m) \, L_{n+m} + \frac{1}{12} \, n \, (n^2-1) \, \delta_{n+m,0}, \qquad \left[ L_n, J_m \right] = - m \, J_{n+m}.
\end{equation}

Primary states are labeled by the momenta $u$ and $\bar u$ of the boson, which fix the eigenvalues of $J_0$ and $\bar J_0$:
\begin{equation}
    J_0 \ket{u} = \frac{u}{2} \ket{u}, \qquad \bar{J}_0 \ket{\bar{u}} =  \frac{\bar{u}}{2} \ket{\bar{u}}.
\end{equation}
Consequently, the conformal dimensions are
\begin{equation}
    h = e^{i \pi \delta}\frac{u^2}{4}, \qquad \bar h= e^{i \pi \delta}\frac{\bar u^2}{4}.
\end{equation}

Considering a spacelike boson ($\delta=0$) on a non-compact target space, the charges are real and equal $u = \bar{u} \in \mathbb R$, yielding equal conformal dimensions $h= \bar{h} = \frac{u^2}{4}$. If the spacelike boson is compactified on a circle with radius $R$, the momenta are discretized as
\begin{equation}
    u =   \frac{\mathfrak{p}}{R} + \mathfrak{w} \, R, \qquad \bar{u} =   \frac{\mathfrak{p}}{R} -\mathfrak{w} \, R ,
\end{equation}
where $(\mathfrak{p}, \mathfrak{w}) \in \mathbb{Z}^2$ are the momentum and winding number, respectively. The corresponding conformal dimensions are then different: $h = \frac{u^2}{4}$ and $\bar h = \frac{\bar u^2}{4}$. 

On the other hand, for a timelike boson ($\delta=1$), the structure remains identical, except that now the conformal dimensions are negative.

\section{Stringy corrections to target-space geometries}\label{sec:alpha_corrections}

In the following we determine the $1/k$-corrected geometry of the charged 2D black hole from the corresponding uncharged background by exploiting the solution-generating map presented in \cite{Chen:2022}, but already used in a closely related form in \cite{Horowitz:1997, Sen:1995}. 

The idea is to start from a neutral solution with a time direction and an extra compact direction, to which we apply a three-step sequence of transformations: first, a boost mixing the two directions adds momentum along the compact circle; next, a T-duality transformation along this direction converts the momentum into winding; finally, a second boost reintroduces momentum, yielding a background that carries both momentum and winding charges. All three operations correspond to $O(2,2)$ transformations of the torus spanned by these two directions. In Euclidean signature, the boosts become rotations with imaginary parameters, which explains the origin of the analytic continuation used below.

The $1/k$-corrected uncharged $\frac{\SLR}{U(1)}$ black hole can be derived either algebraically \cite{Dijkgraaf:1992}, or from the quantum effective action of the WZW model \cite{Tseytlin:1994, Sfetsos:1993, Bars:1993}. Overall, the uncharged seed background in Euclidean signature takes the form
\begin{equation}\label{eq:uncharged_alpha_corr}
    \begin{split}
        ds^2 & = (k-2) \left( \frac{  \tanh ^2(\rho )}{1- \frac{2}{k} \tanh^2(\rho)} d \theta^2 + d \rho^2\right), \\
        \Phi & = \Phi_0 - \frac{1}{2} \ln \left(\cosh ^2(\rho )\right) - \frac{1}{4} \ln \left( 1- \frac{2}{k} \tanh^2(\rho) \right),
    \end{split}
\end{equation}
and reduces to the analytic continuation of \eqref{eq:uncharged_2d_rn} in the large $k$ limit. Exact backgrounds are not unique: local field redefinitions of the metric and dilaton reshuffle their $1/k$ corrections, and \eqref{eq:uncharged_alpha_corr} is the background in the CFT scheme read off from the gauged WZW model. Crucially, the asymptotic data are scheme-independent.

Using this result, we can compute from first principles the dilaton gradient of the asymptotic linear-dilaton CFT discussed in Section \ref{sec:uncharged_euclidean}. In terms of the proper radial coordinate $\rho'= \rho \sqrt{k-2}$, we obtain
\begin{equation}\label{eq:exact_dilaton_gap}
    \Phi \xrightarrow[]{\rho \gg 1} - \frac{\rho'}{\sqrt{k-2}},
\end{equation}
which matches the value of the dilaton gap $V$ found in \eqref{eq:uncharged_dilaton_gap} by equating the central charge of the asymptotic CFT with that of the exact coset. In addition, we can compute the shift in the asymptotic mass of the winding condensate living in a linear dilaton background. From  \eqref{eq:uncharged_alpha_corr} we have
\begin{equation}\label{eq:mass_shift_appendix}
    (\nabla \Phi)^2 \xrightarrow[]{\rho \to \infty} \frac{1}{k-2}, \qquad \nabla^2 \Phi \xrightarrow[]{\rho \to \infty} 0,
\end{equation}
reproducing the result discussed around \eqref{eq:uncharged_mass_shift_dilaton}. Further discussion of the effects associated with the $1/k$-corrections of the 2D black hole can be found in \cite{Giveon:2015, Giveon2:2016}.

Although the exact charged geometry could be found by following similar steps as in \cite{Dijkgraaf:1992, Tseytlin:1994, Sfetsos:1993}, here we employ the $O(2,2)$ solution-generating technique to endow the above background with momentum and winding charges \cite{Giveon:1994, Giveon:1992}. 
 
To start, we consider a $D$-dimensional Euclidean theory compactified on a two-torus $\mathbb T^2$ formed by the thermal circle and an auxiliary internal compact direction. Reducing the theory on $\mathbb T^2$ yields a $(D-2)$-dimensional theory which possesses a global $O(2,2)$ symmetry. In particular, the torus moduli are collected in the matrix
\begin{equation}\label{eq:t_matrix}
    T =\begin{pmatrix} 
    g^{-1} & -g^{-1}B \\
    Bg^{-1} & \, \, \, g-Bg^{-1}B
    \end{pmatrix},
\end{equation}
where $g$ and $B$ are the metric and the $B$-field components on $\mathbb T^2$. Under an $O(2,2)$ transformation $\Omega$, the above matrix transforms as $T \to \Omega T \Omega^T$. 

To preserve the winding condensate in the seed background, we require $\Omega$ to leave the winding quantum numbers invariant. The subgroup of $O(2,2)$ satisfying this constraint can be parametrized by 
\begin{equation}\label{eq:tr_o22}
\Omega=\exp\!\big(\tfrac{v-u}{2}\gamma_2\big)
\exp\!\big(\tfrac{u+v}{2}\gamma_1\big),
\end{equation}
where $u$ and $v$ are two free parameters, whereas the commuting generators $\gamma_1$ and $\gamma_2$ read
\begin{equation}
    \gamma_1 = 
    \begin{pmatrix}
        0 & 1 & 0 & 1\\
        0 & 0 & -1 &  0\\
        0 & 0 & 0 &  0\\
        0 & 0 & -1 &  0
    \end{pmatrix}, \qquad 
    \gamma_2 = 
    \begin{pmatrix}
        0 & -1 & 0 & 1\\
        0 & 0 & -1 &  0\\
        0 & 0 & 0 &  0\\
        0 & 0 & 1 &  0
    \end{pmatrix}.
\end{equation}
 
Explicitly, we consider the seed metric on $\mathbb T^2$ to be
\begin{equation}
    ds^2 = \tilde R^2 d\theta^2 + \tilde r^2 dy^2,
\end{equation}
with dilaton $\tilde{\Phi}$. Both the internal circle (labeled by $y$) and the thermal circle are assumed to be of size $2 \pi$. Applying $\Omega$ yields the transformed background 
\begin{equation}\label{eq:charged_sol}
ds^2=R^2d\theta^2+r^2(dy+A_1\,d\theta)^2\,, \qquad B=A_2 d\theta \wedge dy,
\end{equation}
where
\begin{equation}\label{eq:charged_parameters}
\begin{aligned}
R^2&=\frac{\tilde r^2\tilde R^2}{(\tilde r^2+u^2\tilde R^2)(1+v^2\tilde r^2\tilde R^2)}, \qquad r^2=\frac{\tilde r^2+u^2\tilde R^2}{1+v^2\tilde r^2\tilde R^2}\,,\\
A_1&=-\frac{u\tilde R^2}{\tilde r^2+u^2\tilde R^2}\,,\qquad \qquad \qquad \quad \,
A_2=-\frac{v\tilde r^2\tilde R^2}{1+v^2\tilde r^2\tilde R^2}\,.
\end{aligned}
\end{equation}
The asymptotic values of the gauge fields are related to the momentum and winding chemical potentials as
\begin{equation}\label{eq:charged_asymptotic_gauge}
    A_1=-iR\mu_p, \qquad A_2=-iR\mu_w.
\end{equation} 
Moreover, the dilaton transforms as
\begin{equation}
    e^{-2 \tilde{\Phi}} \tilde{R} \tilde r= e^{-2 \Phi} R r.
\end{equation}
Since $R\sim\tilde R$ as $\tilde R\to0$, regularity of the transformed metric at the horizon is guaranteed whenever the seed metric is regular.

It is worth noting that while the above framework is strictly valid only in the asymptotic region, the authors of \cite{Chen:2022} argued that this solution-generating method can be extended to a general CFT, yielding the same asymptotic parameters \eqref{eq:charged_parameters}.

The thermodynamics of the two solutions are related because the action is $O(2,2)$ invariant. Hence, the on-shell actions coincide once the boundary data are mapped into each other, and the partition functions coincide: 
\begin{equation}
\ln Z(R,r,\mu_p,\mu_w,\Phi)=\ln \tilde Z(\tilde R,\tilde \Phi)\,,
\end{equation}
from which the charges conjugate to the chemical potentials $\mu_p$ and $\mu_w$ read
\begin{equation}
    Q_p = -\frac{1}{2 \pi R} \partial_{\mu_p} \ln Z, \qquad Q_w = -\frac{1}{2 \pi R} \partial_{\mu_w} \ln Z.
\end{equation}
Defining the variables 
\begin{equation}\label{eq:alphagamma}
\tanh\alpha=\mu_p r\,,\qquad \tanh\gamma=\frac{\mu_w}{r}\,,
\end{equation}
we can write the thermodynamic quantities of the charged solution in terms of those of the seed solution as
\begin{equation}\label{eq:thermo}
\begin{split}
R & = \tilde R\cosh\alpha\cosh\gamma\,, \qquad \qquad \quad \, S=\tilde S, \\
M & = \frac{1}{\cosh (\alpha) \cosh(\gamma)} \left(\tilde M + \frac{\tilde S}{2\pi\tilde R}\left(\sinh^2(\alpha)+\sinh^2(\gamma)\right) \right),\\
Q_p&=\frac{r \, \tilde S}{2 \pi R}\sinh(\alpha)\cosh(\alpha)\,,\qquad
Q_w=\frac{\tilde S}{2 \pi r R}\sinh(\gamma)\cosh(\gamma)\,.
\end{split}
\end{equation}
As noted in the main text, this map is designed so that the entropy remains unchanged, $S = \tilde S$. 

Applying this procedure to the uncharged geometry \eqref{eq:uncharged_alpha_corr} with $u=v=\frac{ia}{\sqrt{k}}$ yields the $1/k$-corrected geometry for the charged 2D black hole
\begin{equation}\label{eq:charged_alpha_corr}
\begin{split}
    ds^2 & = (k-2) \left(\frac{\tanh ^2(\rho ) \left( 1-\frac{2}{k} \tanh ^2(\rho )\right)}{\left(1- \frac{2}{k} \tanh ^2(\rho ) - a^2 \left( 1- \frac{2}{k} \right) \tanh ^2(\rho )\right)^2} d \theta^2 + d \rho^2 \right), \\[5pt]
    A _1 & = - \frac{i a (k-2) \sqrt{k} \tanh ^2(\rho )}{k-2 \tanh^2(\rho) -a^2(k-2)\tanh^2(\rho)} d \theta = A_2, \\[5pt]
    \Phi & = \Phi_0 - \frac{1}{2} \ln \left(\cosh ^2(\rho ) \sqrt{1-\frac{2}{k} \tanh ^2(\rho )}\right) -\frac{1}{2} \ln \left( 1 - \frac{a^2 \left(1- \frac{2}{k} \right) \tanh^2 (\rho)}{1-\frac{2}{k} \tanh ^2(\rho )}\right),
\end{split}
\end{equation}
which reduces to the analytic continuation of \eqref{eq:2d_rn} in the large $k$ limit. These expressions completely characterize the stringy charged 2D black hole background, providing the necessary setup to analyze the winding dynamics discussed in Section \ref{sec:charged_euclidean_spectrum}. 

Following the same approach used to derive \eqref{eq:exact_dilaton_gap}, one straightforwardly confirms the dilaton slope of the charged asymptotic CFT presented below \eqref{eq:charged_radius}. Finally, evaluating the shift in the asymptotic mass of the winding condensate for the charged black hole yields the exact same value as in the uncharged case \eqref{eq:mass_shift_appendix}. This is because the charged dilaton differs asymptotically from the seed one only by a constant. 

On the thermodynamic side, the seed solution \eqref{eq:uncharged_2Dbh} has asymptotic thermal radius $\tilde R=\sqrt{k}$ and $\tilde r=1$, from which $R=\frac{\sqrt{k}}{1-a^2}$ and $\mu_p r = \frac{\mu_w}{r} = a$, so that $\alpha=\gamma$. Overall, starting from \eqref{eq:uncharged_bh_mass} and \eqref{eq:uncharged_classical_temp} we obtain the thermodynamics of the charged background \eqref{eq:mass} and \eqref{eq:classical_entropy} by applying \eqref{eq:thermo}. 

Finally, using this machinery, we explain why the local effective inverse temperature of the charged winding condensate (which fixes its local mass) is equal to the local inverse temperature of the uncharged condensate. We follow the strategy outlined in Section \ref{sec:charged_euclidean_spectrum} for computing the asymptotic effective radius, now applied at an arbitrary fixed value of the radial coordinate $\rho$.

At fixed $\rho$, the semiclassical background \eqref{eq:3dmetric} defines a two-torus $\mathbb T^2$ analogous to \eqref{eq:charged_sol} with $x=R_x y$. For the latter the metric and the $B$-field are
\begin{equation}
    g = \begin{pmatrix}
        R^2 + r^2A_1^2 & r^2A_1\\
        r^2A_1 & r^2
    \end{pmatrix}, \qquad B=
    \begin{pmatrix}
        0 & A_2\\
        -A_2 & 0
    \end{pmatrix}.
\end{equation}
The corresponding worldsheet momenta are given by \cite{Polchinski:2007}
\begin{equation}
    p_{\text{\tiny L},i} = n_i +(g_{ij} - B_{ij})W^j, \qquad p_{\text{\tiny R},i} = n_i -(g_{ij} + B_{ij})W^j,
\end{equation}
with $n_i=(\ell, \mathfrak{p})$ and $W^i=(w, \mathfrak{w})$ denoting the momentum and winding numbers along the two directions of the torus, with $i=\theta,y$ indexing the corresponding coordinates. Their norm is $p^2=p_i g^{ij}p_j$.

To connect with Section \ref{sec:charged_euclidean_spectrum}, we project these momenta onto the orthonormal frame $e^1=R d \theta$, $e^2 = r(dy +A_1 d \theta)$ of \eqref{eq:charged_sol}, which decomposes the background into the thermal circle and internal direction:
\begin{equation}
    p_{\text{\tiny 1}} = \frac{p_\theta - A_1 p_y}{R}, \qquad p_{\text{\tiny 2}}= \frac{p_y}{r}, \qquad p^2=p_{\text{\tiny 1}}^2 + p_{\text{\tiny 2}}^2.
\end{equation}
Substituting the asymptotic expressions \eqref{eq:charged_asymptotic_gauge} for the gauge fields with $r = R_x$, $R = R(\infty)$, and $\frac{\mu_w}{r}  =\mu_p r=a$ reproduces \eqref{eq:charged_mom_asympt} with $p_x \equiv p_{\text{\tiny L,2}}$, $u = \frac{\mathfrak{p}}{R_x}+\mathfrak{w}R_x$, and $\bar u = \frac{\mathfrak{p}}{R_x}-\mathfrak{w}R_x$.

The thermal winding mode carries quantum numbers $n_i=(0,0)$ and $W=(1,0)$, for which
\begin{equation}
    p^2_{\text{\tiny L,1}} + p^2_{\text{\tiny L,2}} =  p^2_{\text{\tiny R,1}} + p^2_{\text{\tiny R,2}} \xrightarrow[]{n_i=(0,0), \, W=(1,0)} R^2_{\rm eff} = (g-Bg^{-1}B)_{\theta \theta},
\end{equation}
where $g-Bg^{-1}B$ is precisely the lower-right block of the matrix $T$ in \eqref{eq:t_matrix}, which dictates the norm of the winding states. Because the $O(2,2)$ solution-generating transformation is designed to leave the quantum numbers of the winding condensate invariant, its norm remains invariant as well. Expressing the effective radius as
\begin{equation}
     R^2_{\rm eff} = (R^2+r^2A_1^2)\left(1+\frac{A_2^2}{R^2r^2}\right),
\end{equation}
and applying \eqref{eq:charged_parameters}, we obtain $R_{\rm eff} = \tilde R$, i.e. the effective radius of the charged solution coincides with the thermal radius of the seed geometry point by point in $\rho$. Consequently,
\begin{equation}\label{eq:local_eff_radius}
    R_{\rm eff} (\rho) = \sqrt{k} \tanh \left(\frac{\rho}{\sqrt{k}} \right),
\end{equation}
so that the local effective inverse temperature $\beta_{\rm eff}(\rho)= 2 \pi R_{\rm eff}(\rho)$ matches \eqref{eq:charged_eff_temp}.

\section{Effective action for the winding condensate}\label{sec:thermal_action}

The canonical ensemble of a string theory at temperature $T=1/\beta$ is described by the Euclidean theory compactified on a spatial manifold times a thermal circle of circumference $\beta$ \cite{Atick:1988}. To eliminate explicit factors of $2\pi$, we parametrize the thermal circle by its radius $R$, where $\beta = 2\pi R$. The total spacetime has $D=d+1$ dimensions: $d$ non-compact Euclidean directions plus the thermal circle. Throughout this section, we focus on the bosonic string and explicitly restore the string length scale $\alpha'$ for clarity. 

To start, let us consider the closed-string ground state with winding $w=\pm1$ around the thermal circle and no momentum along it. Its mass is given by
\begin{equation}\label{eq:mass_bos}
m^2 = \frac{R^2-R_{\text{\tiny H}}^2}{\ap^2},
\end{equation}
where $R_{\text{\tiny H}} = 2 \sqrt{\ap}$ is the Hagedorn radius. At $R=R_{\text{\tiny H}}$ the winding mode becomes massless, for $R<R_{\text{\tiny H}}$ it turns tachyonic, whereas for $R$ slightly above $R_{\text{\tiny H}}$ this mode is light and must be retained in any low-energy effective description of the thermal system. The winding mode couples to the local geometry through the spatial variation of the radius of the thermal circle, which we parametrize as
\begin{equation}\label{eq:radion}
R(x)=R\,e^{\vp(x)},\qquad \vp\to0 \text{ as } |x|\to\infty,
\end{equation}
where $\vp$ is the radion field, and $R \equiv R(\infty)$ is the asymptotic radius. 

Dimensional reduction of classical string theory on the thermal circle yields the $d$-dimensional effective action \cite{Horowitz:1998, Chen:2022}
\begin{equation}\label{eq:thermal_action}
I_d=\frac{1}{16\pi \GN}\int d^dx\,\sqrt{g_d}\, e^{-2\Phi_d}\Big[- \mathcal R-4(\nabla\Phi_d)^2+(\nabla\vp)^2+|\nabla\chi|^2+m^2(\vp)|\chi|^2\Big]+\dots,
\end{equation}
where $g_d$ is the $d$-dimensional metric, $\mathcal R$ its Ricci scalar, and $\Phi_d$ the $d$-dimensional dilaton, related to the $D$-dimensional one by the local inverse temperature $e^{-2\Phi_d}=\beta(x)\,e^{-2\Phi_D}$. The scalar $\chi$ represents the winding mode; since the string can wrap the thermal circle in either direction, $\chi$ is a complex field. However, for the configurations of interest, its phase is constant and $\chi$ can be taken to be real and positive. Plugging \eqref{eq:radion} into \eqref{eq:mass_bos} and expanding in powers of $\vp$, the position-dependent mass becomes 
\begin{equation}\label{eq:mass_expansion}
m^2(\vp)=m^2(\infty)+\frac{\kappa}{\ap}\,\vp+\frac{\kappa}{\ap}\,\vp^2+\dots,
\qquad
m^2(\infty) \simeq\frac{\kappa\,(R-R_{\text{\tiny H}})}{\ap\,R_{\text{\tiny H}}},
\end{equation}
where the dimensionless constant $\kappa$ is defined as 
\begin{equation}
\kappa= \ap R\,\partial_R m^2\big|_{R=R_{\text{\tiny H}}}=8.
\end{equation}
The above expansion is justified as long as $0<R-R_{\text{\tiny H}}\ll\sqrt{\ap}$ ($T \lesssim T_{\text{\tiny H}}$) so that $m^2(\infty)$ is small enough $0<\ap m^2(\infty)\ll1$ and can be linearized in $R-R_{\text{\tiny H}}$. The asymptotic mass has dimension one and acts as a relevant coupling. The terms $(\nabla\vp)^2$, $|\nabla\chi|^2$, $m^2(\infty)|\chi|^2$ and $\vp|\chi|^2$ all scale as $m^6(\infty)$, while higher-order interactions such as $|\chi|^4$ and $\vp^2|\chi|^2$ scale as $m^8(\infty)$. In addition, gravitational back-reaction enters through dimension-ten operators. Consequently, all these operators are suppressed by powers of $\ap m^2(\infty) \ll 1$. Hence, by setting the metric to be flat and the dilaton constant, the action reduces to
\begin{equation}\label{eq:HP}
I_d=\frac{\beta}{16\pi\GN}\int d^dx\left((\nabla\vp)^2+|\nabla\chi|^2+\left(m^2(\infty)+\frac{\kappa}{\ap}\vp\right)|\chi|^2 \right),
\end{equation}
where the asymptotic value of $\Phi_D$ has been absorbed into $\GN$. Regions where the thermal circle shrinks ($\vp<0$) lower the local mass of the winding state, creating an attractive self-interaction that represents the stringy analogue of the gravitational attraction. 

The equations of motion resulting from \eqref{eq:HP} are
\begin{equation}\label{eq:eom_thermal}
\begin{split}
\nabla^2\chi - \left( m^2(\infty)+\frac{\kappa}{\ap}\vp \right) \chi & = 0, \qquad2\nabla^2\vp - \frac{\kappa}{\ap}|\chi|^2 = 0.
\end{split}
\end{equation}
The equation for $\vp$ is a Poisson equation sourced by the winding density $|\chi|^2$. Imposing vanishing boundary conditions at infinity gives 
\begin{equation}\label{eq:phi-sol}
\vp(x)=-\frac{\kappa}{2(d-2)\omega_{d-1}\ap}\int d^dy\,\frac{|\chi(y)|^2}{|x-y|^{d-2}}, \qquad  \omega_{d-1} = \frac{2 \pi^{\frac{d}{2}}}{\Gamma \left( \frac{d}{2} \right)},
\end{equation}
where $\omega_{d-1}$ is the volume of the unit $(d-1)$-sphere. Because $\vp < 0$ everywhere, the thermal circle shrinks wherever the winding condensate develops. Substituting \eqref{eq:phi-sol} into \eqref{eq:eom_thermal} yields a non-linear, non-local Schr\"odinger-type equation for $\chi$:
\begin{equation}\label{eq:integro}
-\nabla^2\chi(x)-\frac{\kappa^2}{2(d-2)\omega_{d-1}\ap^2}\int d^dy\,\frac{|\chi(y)|^2}{|x-y|^{d-2}}\;\chi(x)=- m^2(\infty)\,\chi(x) .
\end{equation}
By reformulating the above integro-differential equation as an eigenvalue problem, the authors of \cite{Chen:2022} established that normalizable solutions exist exclusively in $2<d<6$. Specifically, considering configurations that are spherically symmetric, monotonically decreasing, and regular at the origin, the fields exhibit the asymptotic behavior 
\begin{equation}\label{eq:asympt}
\chi(r)\sim r^{-\frac{d-1}{2}}e^{-m(\infty) r}, \qquad \vp \sim- \frac{1}{r^{d-2}}, \qquad r \longrightarrow \infty.
\end{equation}
Here, the exponential tail for $\chi$ reflects a free massive mode, whereas the power-law tail of $\vp$ represents the Newtonian field generated by the total winding condensate. 

Finally, a solution to \eqref{eq:eom_thermal} is classically reliable whenever quantum fluctuations can be neglected. Since the on-shell action scales as $m(\infty)^{6-d}/g_s^2$, this requires 
\begin{equation}\label{eq:gbound}
\frac{R-R_{\text{\tiny H}}}{\sqrt{\ap}}\gtrsim g_s^{\frac{4}{6-d}},
\end{equation}
with $g_s$ being the string coupling. Overall, \eqref{eq:HP} is valid within the window $g_s^{\frac{4}{6-d}}\ll (R-R_{\text{\tiny H}})/\sqrt{\ap}\ll 1$; closer to $T_{\text{\tiny H}}$ the system transitions to a gas of highly excited free strings \cite{Susskind:1993, Horowitz:1997, Horowitz:1998}. Higher-order corrections to this picture have been recently investigated in \cite{Balthazar:2024}.

To study the thermodynamics of the winding condensate, we consider the thermal partition function. Given $\ln Z=-I_d$, the winding mode entropy is obtained via $S_{\rm w}=(1-\beta\partial_\beta)\ln Z$. In particular, the derivative is taken by fixing the $D$-dimensional dilaton, so that the explicit factor of $\beta$ in front of the action does not contribute to the entropy. Overall, only the explicit temperature dependence of $m^2$ contributes. To leading order in $R - R_{\text{\tiny H}}$, the winding entropy evaluates to 
\begin{equation}\label{eq:entropy}
S_{\rm w}=\frac{\beta}{16\pi\GN}\int d^dx\,\sqrt{g_d} \,\frac{2\beta^2}{(2\pi\ap)^2}\,|\chi|^2
\;\simeq\;\frac{\kappa\,\beta_{\text{\tiny H}}}{16\pi\GN\,\ap}\int d^dx\,|\chi|^2.
\end{equation}
For a winding configuration where the thermal circle never shrinks, the entropy reads $S_{\rm w} \sim 1/\GN \propto1/g_s^2$. For a local $D$-dimensional Lagrangian on a geometry without a contractible circle, the entropy would vanish; here it is non-zero because $m^2(\infty)$ depends on the non-local thermal radius $R$. In the Lorentzian picture, these states are the microstates of a long, highly excited, self-gravitating string \cite{Horowitz:1998}. 

These results are directly applicable to the near-horizon region of the 2D black holes, where winding modes naturally condense because the winding number is not conserved at the tip of the cigar. However, the action \eqref{eq:HP} cannot be applied directly to the 2D black hole, as it assumes a flat metric and a constant dilaton background. Therefore, re-evaluating the general action \eqref{eq:thermal_action} yields
\begin{equation}
I_{\rm eff} = \frac{1}{16 \pi G_N} \int_0^\infty d \rho \,\beta_{\text{\tiny BH}}(\rho) \,e^{-2 \Phi} \left(-4(\nabla\Phi)^2 +|\nabla\chi|^2+m^2 (\rho) |\chi|^2\right).
\end{equation}
Note that we set $8 \pi G_N=1$ in the main text. By redefining $\hat{\chi} = e^{-\Phi} \chi$, we obtain an effective expression for the mass 
\begin{equation}
m^2(\rho)= \frac{R^2(\rho) - R^2_{\text{\tiny H, eff}}}{\ap^2}, \qquad R^2_{\text{\tiny H, eff}} = R_{\text{\tiny H}}^2 - \ap^2 \left( (\nabla\Phi)^2 - \nabla^2 \Phi \right),
\end{equation}
where the local radius $R(\rho)$ for both the uncharged and charged cases is given by \eqref{eq:local_eff_radius}. The effect of the dilaton gradient is then to increase the local Hagedorn temperature. Regardless of the charge, using the $\ap$-corrected geometries of the 2D black hole determined in Appendix \ref{sec:alpha_corrections}, the asymptotic mass and the profile of the winding mode can be explicitly written as \cite{Chen:2021, Kazakov:2002}
\begin{equation}\label{eq:wind_2dbh}
    m^2(\infty) = \frac{(k-3)^2}{\ap(k-2)}, \qquad \hat{\chi} \sim e^{-m(\infty)\rho}, \quad \rho \longrightarrow \infty,
\end{equation}
where $\rho$ is the proper radial distance. Hence, the condensate is normalizable for $k>3$ and becomes non-normalizable at $k=3$. Evaluating the entropy \eqref{eq:entropy} gives \cite{Chen:2021}
\begin{equation}
S_{\rm w}\sim e^{-2\Phi_0}\left(\frac{1}{k-3}+ \dots\right),
\end{equation}
which diverges as the condensate becomes non-normalizable at $k\to3$. Since the black hole entropy is proportional to $e^{-2 \Phi_0}$ without a pole at $k=3$, the divergence of $S_{\rm w}$ signals the breakdown of the condensate description as $k \to 3$ and a phase transition away from the smooth black hole geometry.

\newpage

\bibliographystyle{JHEP}
\bibliography{cite}

\end{document}